\documentclass[letterpaper,twocolumn,10pt]{article}
\usepackage{usenix2019_v3}
\usepackage{amsmath,amssymb,amsfonts}
\usepackage{graphicx}
\usepackage{booktabs}
\usepackage{array}
\usepackage{adjustbox}
\usepackage[font=small,labelfont=bf,labelsep=period,skip=4pt]{caption}
\usepackage{enumitem}
\usepackage[numbers,sort&compress]{natbib}
\usepackage{xurl}
\usepackage{pifont}

\newcommand{\fitwidth}[1]{\adjustbox{max width=\linewidth}{#1}}
\newcommand{\sys}{CARTA}

\newcommand{\papertitle}{CARTA: Coordinating Session Admission, Context Compaction,\\ and Cache Eviction for Memory-Constrained LLM Agent Serving}

\makeatletter
\renewcommand{\paragraph}{\@startsection{paragraph}{4}{\z@}{0.5ex \@plus .2ex \@minus .1ex}{-0.5em}{\normalfont\normalsize\bfseries}}
\makeatother

\setlist{itemsep=1pt,parsep=0pt,topsep=3pt,partopsep=0pt,leftmargin=1.2em}

\begin{document}

\date{}
\title{\Large \bf \papertitle}
\author{
{\rm Yanhang Shi}\\
Stony Brook University\\
{\normalsize\rm\texttt{yanhang.shi@stonybrook.edu}}
\and
{\rm Jian Li}\\
Stony Brook University\\
{\normalsize\rm\texttt{jian.li.3@stonybrook.edu}}
\and
{\rm Yong Liu}\\
New York University\\
{\normalsize\rm\texttt{yongliu@nyu.edu}}
}
\maketitle

\begin{abstract}
Batch agent workloads run concurrent multi-step sessions on a shared serving engine, overlapping tool execution with model inference. The growing prefix caches limit concurrency under a fixed GPU memory budget: admitting too many sessions can trigger repeated cache eviction followed by context recomputation, leading to throughput collapse. Context compaction reduces per-session memory footprints to enable higher concurrency, but the modified contexts may no longer match cached prefixes, triggering KV state recomputation. We present \sys{}, which leverages anticipated context reductions to guide session admission and cache eviction decisions ahead of actual context compaction. The harness generates a compaction plan for each idle session by selectively masking older tool results, weighing the cumulative token savings across future requests against the expected cost of recovering the masked results. Admission control dynamically adjusts the concurrency cap based on the projected post-compaction memory footprints of idle sessions. The eviction policy selects idle sessions by weighing the immediate memory reclaimed through eviction and the sustained memory savings from compaction against the expected re-prefill cost. The engine applies a compaction plan at prefix lookup only if it preserves all reusable cached tokens.
We implement \sys{} on vLLM. In memory-constrained SWE-bench replays, \sys{} improves mean request throughput by 14--32\% over Concur, an adaptive admission controller for agent serving.
In a separate model-in-the-loop study of 106 continuations from 49 SWE-bench Verified tasks, \sys{} reduces cumulative context tokens by 36\% while incurring only a marginal decrease in the continuation resolution rate (71.7\% versus 72.6\% without compaction).

\end{abstract}

\section{Introduction}\label{sec:introduction}

Batch agent workloads run many tool-using sessions on a shared, self-hosted serving engine. Such workloads arise in benchmark evaluation, synthetic data generation, and reinforcement learning~\citep{concur,rstar2,venusrl}. Each session alternates between model inference and tool execution: the model calls a tool, such as a shell command or a test run, and the tool's result joins the context for its next step~\citep{sweagent,openhands}. Serving these sessions concurrently allows the GPU to process inference requests from active sessions while idle sessions wait for  tool results, improving the aggregate throughput.

As a session progresses, its prompt grows with successive model responses and tool results. Prefix caching lets later requests of the same session reuse the   state computed for earlier context~\citep{vllm,sglang}. Ideally, an idle session’s state should remain resident in GPU memory for reuse when its next request arrives. The combined footprint of active and idle sessions therefore grows with both the number of concurrent sessions and the history each session accumulates.

\textbf{Memory-bound vs. Compute-bound Admission.} Session admission controls  the total number of live sessions, both active and idle. \textit{Memory-bound} admission stops  admitting new sessions when the caches of concurrent sessions fill up the GPU memory. Idle sessions residing in GPU memory limit the number of requests that can be processed concurrently. To achieve high GPU utilization, \textit{compute-bound} admission continues to admit new sessions while evicting idle sessions out of the context cache. However, an evicted idle session is forced to recompute its context when it reactivates.
This extra re-prefill work competes for GPU with the other active sessions. It can delay their execution and prolong their memory occupancy, increasing pressure on the remaining caches. This vicious eviction-recomputation cycle leads to throughput collapse~\citep{concur,kairos,misat,basin}.

\textbf{Admission and Eviction with Context Compaction.} To mitigate context growth over increasingly long sequences of tool invocations, agent harnesses already employ \textit{context compaction} techniques that mask, discard, or summarize earlier tool outputs~\citep{sweagent,lindenbauer,claudedocs,openhands}.
Context compaction can be applied to both active and idle sessions.
We prepare compaction plans while sessions are idle and apply them to returning requests only when the reusable cached prefix ends at or before the first edit.
With compaction in the loop, admission control makes decisions based not only on the current memory footprint of live sessions but also on the additional memory that can potentially be reclaimed through compaction. Meanwhile, memory savings come at the cost of additional computation for re-prefill and potential tool re-execution. For summarization-based compaction, the KV states of the summarized context must be computed from scratch. For masking-based compaction, the context after the first masked token may need to be recomputed. Furthermore, if a previously discarded tool output is needed in subsequent reasoning steps, the system may have to re-execute the tool to recover it. Ideally, the system should prioritize evicting and compacting sessions that offer greater memory savings, while incurring lower expected computational costs for re-prefill and tool output recovery. Due to multi-turn nature of agent workloads, the trade-offs between memory savings and computational overhead must be evaluated in terms of both their immediate and long-term impacts on system performance.

Recent work has addressed individual aspects of these trade-offs. ReCAP and ReFold consider prefix reuse when reducing context~\citep{recap,refold}, while Contexture uses runtime cache residency to decide when to remove context~\citep{contexture}. Aggron schedules summarization during queue stalls~\citep{aggron}, and Tangram accounts for compressed physical KV footprints when scheduling~\citep{tangram}.
 A comprehensive treatment remains lacking.
We therefore ask:
\vspace{-0.1in}
\begin{quote}
\textit{How can we coordinate context compaction, session admission, and cache eviction to sustain high throughput under a fixed GPU memory budget?}
\end{quote}

\begin{figure}[t]
\centering
\includegraphics[width=\columnwidth]{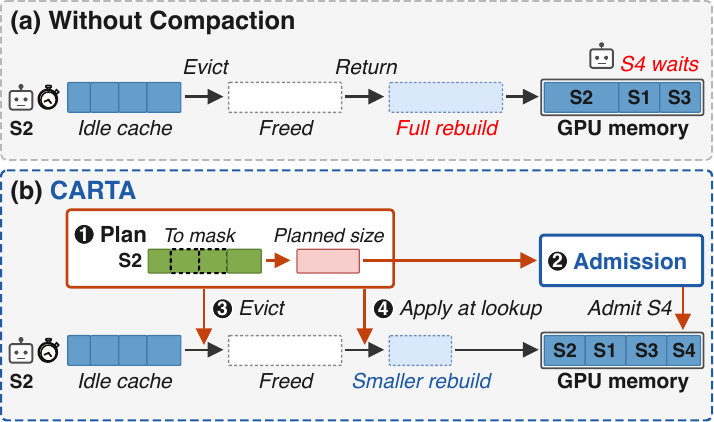}
\caption{\sys{}'s planned context reductions guide admission and eviction before any context is rewritten. (a)~Without compaction, S2 rebuilds its full context and S4 waits. (b)~Admission counts S2 at its planned compacted size and admits S4. Eviction releases S2's resident cache, and the engine applies its plan at a later prefix lookup so S2 rebuilds a smaller context.}
\label{fig:intro}
\end{figure}

\textbf{Key Insight: use planned compaction to guide admission and eviction.} An evicted session does not have to retain its entire context history for reconstruction upon reactivation. The harness can identify older tool results to be replaced with fixed placeholders and calculate the reduction in the existing history before rewriting it. Admission estimates  sustainable concurrency by anticipating  these planned reductions. Eviction can weigh immediate memory release and subsequent compaction savings against the cost of rebuilding the cache (Figure~\ref{fig:intro}). The engine applies the compaction plan only if the reusable cached prefix ends at or before the first edit, ensuring that compaction does not invalid any reusable cached tokens.

\textbf{Challenges.}
First, the harness selects tool results to mask when a session is evicted, but the engine recomputation cost is determined by the cache state when the session  reactivates. They must coordinate the rewrite and maintain a consistent history for subsequent requests (\textit{Challenge~1}).
Second, removing tool results can create additional work. An agent may need another tool call and another inference request to recover a masked but important tool result. Selecting results therefore requires weighing savings over subsequent requests against the expected cost of recovering the information (\textit{Challenge~2}).
Third, the anticipated memory savings from compacting an idle session may not be fully realized if an active session shares the context targeted for compaction. Overestimating the savings can recreate the eviction-recomputation  cycle, while ignoring them can unnecessarily limit session concurrency. Admission and eviction must account for when reductions can take effect and how sessions continue to grow (\textit{Challenge~3}). Section~\ref{sec:motivation} elaborates  on these challenges.

\textbf{Our Approach:}
We present \textbf{\sys{}}, a serving system that implements this coordination across the agent harness and inference engine. Its compaction, masking, admission, and eviction mechanisms directly address the three challenges:

\emph{Prefix-preserving Compaction (Challenge~1).}
The harness sends a compaction plan with each request. At every prefix-cache lookup before the request's first memory allocation, the engine applies the plan only if it preserves all reusable cached tokens. Repeated checks capture opportunities created while the request waits in the queue. The engine reports whether it applied the plan, and the harness adopts the corresponding history so that subsequent requests extend the context actually used by the model (\S\ref{sec:design-ebc}).

\emph{Re-fetch-aware Tool Result Masking  (Challenge~2).}
The harness constructs masking plan by weighing the context tokens saved across future requests against the expected cost of regenerating a removed result again. This cost accounts for both an additional inference request and retaining the recovered result in later contexts. Estimates learned from the model's own sessions guide which results to mask (\S\ref{sec:design-price}).

\emph{Compaction-aware Admission and Eviction (Challenge~3).} Admission control uses projected post-compaction memory footprints for idle sessions and current memory footprints for queued and running requests. It adapts the concurrency limit as these sizes change, without a manually tuned cap  (\S\ref{sec:design-door}).
To reclaim memory, eviction selects idle sessions based on their compaction plans.  It weighs the immediate memory reclaimed through eviction and the sustained memory savings from compaction across future rounds against the re-prefill cost upon session reactivation
(\S\ref{sec:design-evict}).

\textbf{Results:} We implement \sys{}'s compaction, admission and eviction on vLLM. In memory-constrained SWE-bench replays, \sys{} improves mean request throughput by 14--32\% over Concur on the same engine. In a separate study of 106 continuations from 49 SWE-bench Verified tasks, re-fetch-aware masking achieves a resolution rate of 71.7\%, compared with 72.6\% without compaction, while using 36\% fewer cumulative context tokens.

\section{Background and Motivation}
\label{sec:motivation}
\def\motivSlowdown{about four times}
Context compaction can fit more concurrent agent sessions into a fixed GPU memory budget. But its throughput benefit depends on when contexts are rewritten, which information is removed, and how admission responds.

\subsection{Agent Sessions, Prefix Caching, Compaction and Motivation Experiments}
\label{sec:background}

\noindent\textbf{Sessions.} A \emph{session} alternates between inference requests and tool calls. The harness maintains its history and appends each model response and \emph{tool result} to the next prompt. The engine \emph{prefills} uncached tokens to compute their keys and values (the \emph{KV cache}), then \emph{decodes} the next action. A session is \emph{live} from admission to completion. A session is \emph{idle} during tool execution and becomes \emph{active} once the tool results return and its subsequent inference request is sent to the engine. Admission holds new sessions in an \emph{admission queue} and regulates the population of live sessions. A \emph{static cap} imposes a fix upper bound on the number of live sessions.

\noindent\textbf{Prefix caching.} The engine retains computed state in a GPU memory \emph{pool} so returning requests reuse compatible prefixes and prefill only the remainder~\citep{vllm,sglang}. Eviction removes resident state without shortening the \emph{logical context}, the text sent to the model. In our engine, a queued request's prefix remains evictable until execution allocation. Lost state must be re-prefilled. A returning request is \emph{cold} if less than 5\% of its prompt is cached, and a run is \emph{all-cold} if cold returns dominate for a sustained period (Appendix~\ref{app:metrics-systems}).

\noindent\textbf{Compaction.} Harnesses shorten histories to limit context length or cost. Tool results account for about two thirds of final context in our replay libraries (Appendix~\ref{app:setup}). Rolling masking replaces all but the latest ten results with placeholders~\citep{sweagent,lindenbauer}. Clearing replaces older results above a size threshold~\citep{claudedocs}, while summarization rewrites history using a model call~\citep{openhands,claudedocs}. Shorter contexts require less state cache,  but edits can invalidate cached work. Recovering removed information may require another tool call, a \emph{re-fetch}. Memory is thus freed in two ways, by evicting a cache or by compacting a session.

\noindent\textbf{Setup.} We conducted experiments to provide quantitative evidence for our design motivations. We use Qwen3.5-9B~\citep{qwen35} on our engine with a 10.9\,GiB cache pool. We replay initial segments of 119 mini-SWE-agent trajectories (\emph{base library}) or complete trajectories subject to the context limit (\emph{long sessions}). Arrivals keep admission limiting concurrency
(Appendices~\ref{app:setup} and~\ref{app:metrics-systems}).

\subsection{Throughput Cliff Triggered by Memory Pressure}
\label{sec:motiv-cliff}

\begin{figure}[t]
\centering
\includegraphics[width=0.7\linewidth]{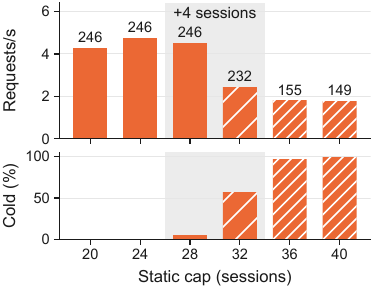}
\caption{Throughput cliff without compaction (base library).
\textit{Top:} requests per second and completed-cohort counts normalized to 246.
\textit{Bottom:} fraction of cold returns. Hatching marks all-cold runs, sparse hatching marks when only one of two runs is all-cold.}
\label{fig:fig_ladder}
\end{figure}

Concurrency overlaps tool execution with inference, but each additional session also adds cache demand. In the memory-constrained setting studied here, increasing concurrency beyond what the cache pool can sustain causes repeated evictions followed by prefills  and can sharply reduce throughput.

\noindent\textbf{Admitting slightly too many sessions halves throughput.} Without compaction, a concurrency cap of 28 performs nearly as well as the best cap, 24, with few cold returns. Raising the cap to 32 halves throughput, and caps of 36 or more produce all-cold runs (Figure~\ref{fig:fig_ladder}). A \emph{loss loop} links memory and compute: lost prefixes require prefill, and longer requests hold memory longer, increasing pressure on other caches. In the overloaded regime, the median request latency is \motivSlowdown{} that observed with a cap of 28. Prior work reports related thrashing~\citep{concur,misat,kairos,basin}.

\noindent\textbf{Existing controls leave logical contexts unchanged.} Retention, scheduling,
{eviction, offloading, and admission control manage cache residency or concurrency~\citep{thunderagent,continuum,autellix,infercept,kvflow,peek,kvresidency,efficientagent,denning1968thrashing,concur}} without shortening the histories later requests require. Compaction can complement them by reducing per-session memory footprint.

\subsection{Compaction Timing Determines Its Re-prefill Cost}
\label{sec:motiv-compaction}

\begin{figure}[t]
\centering
\includegraphics[width=0.75\linewidth]{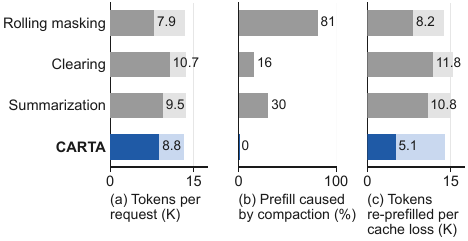}
\caption{Context reduction and prefill cost in long sessions. Existing policies use their best static caps, while \sys{} uses its admission policy (Appendix~\ref{app:metrics-motiv}). (a) Prompt tokens per request. (b) Share of prefill attributed to compaction, including summary calls. (c) Tokens re-prefilled per cache loss. Light bars show uncompacted prompts. Policies differ in selection and timing.}
\label{fig:motiv-compaction}
\vspace{-0.12in}
\end{figure}

Shortening a prompt does not necessarily reduce the work of its next request. If the rewrite invalidates a reusable cached prefix, it introduces context prefill that the original prompt would have avoided.

\noindent\textbf{Harness rewrites can invalidate resident caches.} The evaluated masking, clearing, and summarization policies do not consult runtime cache residency. More than nine in ten rewrites invalidate resident state (Table~\ref{tab:motiv-compaction}).
Rolling masking produces the shortest prompts, yet its rewrites account for 81\% of prefill (Figure~\ref{fig:motiv-compaction}a,b). It also serves fewer requests per second than no compaction (Table~\ref{tab:motiv-compaction} in Appendix~\ref{app:metrics-motiv}).

\begin{figure}[t]
\centering
\includegraphics[width=0.74\linewidth]{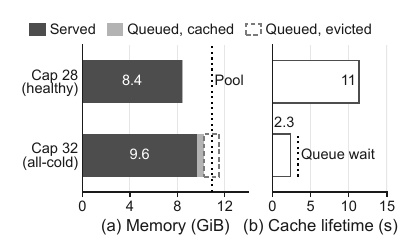}
\caption{Cache state can change after request submission. Base library without compaction. Under memory pressure, running requests leave little capacity for queued requests' evictable prefixes (a), and cache lifetime can fall below engine queue waiting time (b).}
\label{fig:fig_loop}
\end{figure}

\noindent\textbf{Neither the harness nor the engine can time a rewrite alone.}    {The harness knows which content can be removed, but only the engine knows whether that content is still cached when the request runs. ReCAP~\citep{recap}, Contexture~\citep{contexture}, and expiry-aware harnesses~\citep{openclawpruning,claudedocs} time rewrites by cache state, yet decide before the next request is queued. Under memory pressure, this is too early. At a cap of 32, a session's cache remains resident for about 2.3\,s after its request completes and is evicted before the next request exits the queue (Figure~\ref{fig:fig_loop}). A cache present at the decision can be gone when the request runs. The engine makes execution-time decisions based on the actual cache state. Therefore  harness and the engine must coordinate each rewrite and keep a consistent history.}

\textbf{Challenge 1: Preserve cache reuse and history consistency.} \textit{Apply harness-selected edits using execution-time cache state, taking into account changes during queuing, and keep subsequent history consistent with the executed prompt.}

\subsection{What to Mask Depends on How Each Session Continues}
\label{sec:motiv-mask}

Masking a tool result saves context tokens across later requests, but re-fetching it can add a tool call, an inference request, and regenerate the removed content.

\noindent\textbf{Shorter requests can lead to more agent steps.} In our Qwen3.5-27B model-in-the-loop study, rolling masking increases steps to 1.50$\times$ those without compaction, while cumulative context tokens fall only to 0.92$\times$ (\S\ref{sec:eval-quality}).
This session-level measure captures how additional steps can offset shorter prompts.
{A KV-eviction configuration, SinkWin~\citep{streamingllm,h2o,snapkv}, increases steps to 1.84$\times$ (\S\ref{sec:eval-quality}).}

\textbf{Challenge 2: Weigh future savings against recovery cost.} \textit{Tool result masking must account for the requests remaining and the additional requests and context tokens needed to recover removed information.}

\subsection{Impact of Context Compaction on Admission and Eviction}
\label{sec:motiv-admission}
\label{sec:motiv-approach}

\begin{figure}[t]
\centering
\includegraphics[width=0.75\linewidth]{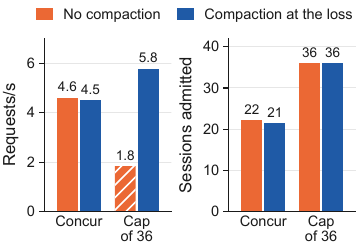}
\caption{Compaction supports higher concurrency, but adding it to the tested Concur configuration provides no throughput gain. \textit{Left:} requests per second. \textit{Right:} mean live sessions. Hatched: all-cold.}
\label{fig:motiv-both}
\end{figure}

To translate reduced per-session memory footprints into higher concurrency, admission control must account for the smaller, compacted contexts of live sessions.

\noindent\textbf{Adding compaction does not automatically increase concurrency.} In our tested Concur configuration, the engine compacts sessions about 420 times per run, yet Concur admits no more sessions (21.4 on average with compaction, 22.2 without) and serves no more requests (Figure~\ref{fig:motiv-both}, Appendix~\ref{app:motiv-compaction}). Compaction alone therefore does not trigger this controller to leverage the memory savings for additional concurrency.

\noindent\textbf{Context reduction supports a higher cap, but cap selection still matters.} At a static cap of 36, compaction raises throughput from about 1.8 to 5.8 requests per second. Caps of 36--44 outperform the best uncompacted cap by about 20\%, but throughput falls again at 48. A good cap setting still changes with the pool size and model (\S\ref{sec:eval-where}).

\begin{figure*}[t]\centering
\includegraphics[width=\textwidth]{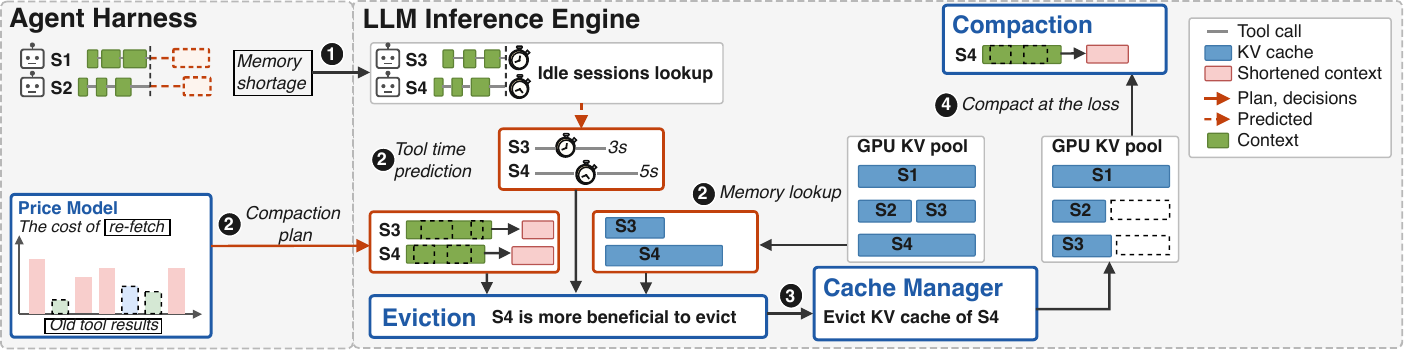}
\caption{An eviction-and-compaction example in \sys{}. The engine combines cache sizes, pending context reductions, and predicted return times to select S4's cache for reclamation. When S4 returns, its request applies the plan at prefix lookup. S3 retains a reusable prefix that extends beyond its first planned edit and therefore runs without compaction. Admission uses the same plans independently (Figure~\ref{fig:admission}).}
\label{fig:overview}
\end{figure*}

\noindent\textbf{Compaction also changes the value of an eviction.}
{Evicting a session immediately reclaims its cache memory, while compaction upon eviction further reduces both the re-prefill cost and the memory footprint upon session reactivation. Sessions with equally sized caches may thus differ substantially in their reconstruction costs and subsequent memory demands, depending on their compaction plans.}

\textbf{Challenge 3: Coordinate admission and eviction with compaction.} \textit{Admission and eviction must consider planned reductions while accounting for current execution demand and the cost of rebuilding caches.}

\begin{table}[t]
\centering
\footnotesize
\caption{Mechanisms relevant to R1--R3. Residency-aware rewriting uses prefix residency or expiration to time rewrites. Re-fetch cost denotes an explicit estimate used in removal selection. {Plan-aware admission and eviction use pending logical reductions to set the number of live sessions, including those waiting on tools, and to choose resident caches to evict.} --: not applicable.}
\label{tab:remedies}
\setlength{\tabcolsep}{2.5pt}
\fitwidth{\begin{tabular}{@{}lccccc@{}}
\toprule
Approach
& \shortstack{Logical\\context\\reduction}
& \shortstack{Residency-\\aware\\rewrite}
& \shortstack{Re-fetch\\cost}
& \shortstack{Plan-aware\\session\\admission}
& \shortstack{Plan-aware\\cache\\eviction} \\
\midrule
Concur~\citep{concur}
& $\times$ & -- & -- & $\times$ & $\times$ \\
Fixed-window masking~\citep{sweagent,lindenbauer}
& $\checkmark$ & $\times$ & $\times$ & $\times$ & $\times$ \\
ReCAP~\citep{recap}
& $\checkmark$ & $\checkmark$ & $\times$ & $\times$ & $\times$ \\
ReFold~\citep{refold}
& $\checkmark$ & $\times$ & $\times$ & $\times$ & $\times$ \\
Contexture~\citep{contexture}
& $\checkmark$ & $\checkmark$ & $\times$ & $\times$ & $\times$ \\
Aggron~\citep{aggron}
& $\checkmark$ & $\times$ & $\times$ & $\times$ & $\times$ \\
\midrule
\sys{}
& $\checkmark$ & $\checkmark$ & $\checkmark$
& $\checkmark$ & $\checkmark$ \\
\bottomrule
\end{tabular}}
\end{table}

\subsection{Opportunity: Plan Context Compactions  Before Applying Them}
\label{sec:motiv-summary}
The three challenges suggest planning a context compaction before applying it. Replacing selected tool results with fixed placeholders determines how many tokens the plan removes from the existing history. Admission and eviction can use this known reduction before the engine applies the rewrite at an eligible prefix lookup.
This leads to three requirements:
\begin{itemize}
\item \textbf{R1: Preserve reusable state and history consistency.} Check residency inside the engine, including after queueing, and apply a plan only when every reusable cached token survives. Keep the harness's history consistent with the executed prompt (Challenge~1).

\item \textbf{R2: Account for recovery cost.} Weigh expected context-token savings across remaining requests against the additional context-token cost of recovering removed information (Challenge~2).

\item \textbf{R3: Use planned compactions in admission and eviction.} Admission must account for the current footprints of queued and running requests and the planned compacted footprints of idle sessions, while adjusting concurrency without a manually tuned cap. Eviction must weigh immediate and subsequent memory savings against re-prefill cost (Challenge~3).
\end{itemize}

Table~\ref{tab:remedies} compares relevant mechanisms in related work.
\sys{} unifies these requirements through \textit{a per-session compaction plan}. Tool result masking  determines the potential context reduction, admission and eviction decisions account for the projected memory savings and re-prefill costs, and execution-time checks determine when compaction can be applied without invalidating reusable KV states.(\S\ref{sec:design}).

\section{\sys{} Design}
\label{sec:design}

Four mechanisms implement the \sys{} design. \emph{Prefix-preserving compaction} checks the plan inside the engine and reports whether it was applied, addressing Challenge~1 (\S\ref{sec:design-ebc}). \emph{Re-fetch-aware pricing} selects results by their expected savings and recovery cost, addressing Challenge~2 (\S\ref{sec:design-price}). \emph{Compaction-aware admission} accounts for planned reductions when setting live-session concurrency (\S\ref{sec:design-door}). \emph{Compaction-aware eviction} uses the same reductions to assess the memory savings and reconstruction cost of reclaiming a cache (\S\ref{sec:design-evict}). Together, the last two mechanisms address Challenge~3.

\subsection{Overview}
\label{sec:design-overview}

\noindent\textbf{Execution flow.}
When a request ends, the harness prices the session's older tool results and prepares a compaction plan (\S\ref{sec:design-price}). It reports the planned reduction
for eviction decisions, attaches the full plan to the session's next inference request, and uses the planned idle footprint in admission (\S\ref{sec:design-door}).

When memory runs short, the engine ranks idle caches using their current sizes, expected return times, and pending reductions (\S\ref{sec:design-evict}). In Figure~\ref{fig:overview}, it evicts S4's cache. Eviction releases cached state but does not rewrite the prompt.
When S4 returns, the engine checks its full prompt and plan at prefix lookup (\S\ref{sec:design-ebc}). It applies the plan only when all reusable cached tokens survive, otherwise retaining the full prompt and checking again while the request waits. The output reports whether the plan was applied, and the harness adopts the corresponding history.

\noindent\textbf{Engine substrate.}
\sys{} uses an engine that retains caches by session. Its cache manager keeps a session's last prompt as one entry, which becomes evictable when the request ends and is reclaimed as a whole. The manager first reclaims caches that cannot serve a future request,  caches of finished sessions, and finally caches of live sessions in the order of when their last requests ended. The compaction-aware eviction policy changes this last order (\S\ref{sec:design-evict}). The harness tags each request with its session and marks the session's last request. Related retention policies appear in prior systems~\citep{pacman,sglang,vllm,kvtether,evolvinginfra}.

\subsection{Prefix-Preserving Compaction}
\label{sec:design-ebc}
\begin{figure}[t]
\centering
\includegraphics[width=\columnwidth]{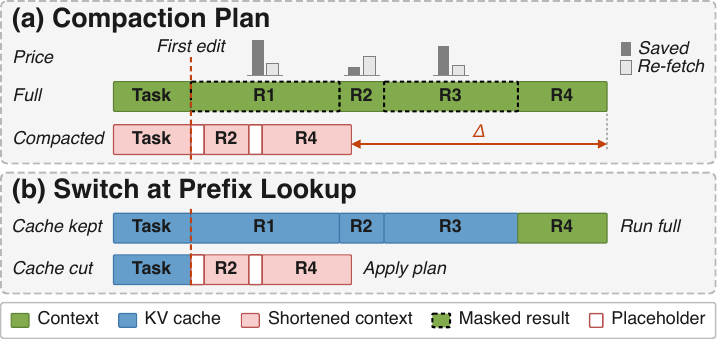}
\caption{{A plan masks the tool results whose savings exceed their expected re-fetch cost~(a), and the engine applies it only if no reusable cached token is lost~(b). Task: system prompt and task; R1--R4: tool results; and  $\Delta$: planned reduction.}}
\label{fig:compaction}
\end{figure}

This module addresses Challenge~1 (\S\ref{sec:motiv-compaction}) by separating content selection from the decision to apply a rewrite. The harness knows the tool-result boundaries, while the engine observes which prefix remains reusable when a request reaches execution. A check before submission can miss cache losses during queuing. \sys{} therefore sends a pending plan with the request, checks it inside the engine, and reports whether it was applied so that the harness maintains a consistent history {Figure~\ref{fig:compaction} illustrates how the compaction plan is generated and applied to an idle session}.

\textbf{\ding{182} The compaction plan.}
When a request ends, the harness selects older tool results for possible masking in the next request. The plan lists the prompt spans to keep and the fixed placeholder tokens to insert. It retains the system prompt, the task, the model's responses, and the text of every tool call. The new tool result appended before the next request remains unmasked. No model call is needed to produce the placeholders.
The plan selects spans from the existing history, so its net token reduction is known before the next tool result arrives. The harness reports this reduction while the session is idle and sends the full plan with the next request. Preparing a plan does not yet change the session's history.

\textbf{\ding{183} The context switch at prefix lookup.}
Before a request's first memory allocation,  {the engine applies the plan only if the tool results it would mask have lost their cached state, that is, if the cached prefix of the full prompt ends at or before the first edited token (Cache Cut in Figure~\ref{fig:compaction}b).} The full and compacted prompts are identical over this prefix, so the rewrite does not invalidate any usable cached tokens. {Otherwise, the request runs with its full prompt and reuses the longer prefix, and the session's single plan is replaced after the request. (Cache Kept in Figure~\ref{fig:compaction}b).} Section~\ref{sec:impl} explains how cache-unit boundaries and recurrent checkpoints determine this prefix. {Because plans mask only tool results, the system prompt is never edited, so sessions keep sharing its cache.}

Complete cache loss satisfies the condition, but is not required. A surviving prefix can also end before the first edit, as in about half of the switches in the systems runs (Appendix~\ref{app:metrics-serving}). The engine checks again at each lookup while the request waits, until its first allocation. Once applied, a plan cannot be reversed. The final cache check and allocation occur in the same scheduling pass. The compacted prompt still requires prefill for its uncached tokens.

\textbf{\ding{184} Adoption.}
With the request's output, the engine reports whether it applied the plan. The harness validates the report against its own plan and commits the corresponding history. A request that ran in full leaves the earlier history unchanged. Subsequent requests extend the committed history until another acknowledged compaction updates it.

A masked historical span remains a placeholder, although a later tool call can retrieve the information again as a new result. After each request, the harness prices the remaining and newly added results to prepare the next plan.

\subsection{What to Mask: Pricing  Tool Results}
\label{sec:design-price}
This module addresses Challenge~2 (\S\ref{sec:motiv-mask}): choose removals whose expected savings outweigh the work needed to recover the information. A fixed retention window does not account for a result's length, its likelihood of being needed again, or the cost of another request in the current session. \sys{} instead prices each tool result using its expected contribution to cumulative context tokens over the rest of the session.

\textbf{\ding{182} The rule.}
Masking a tool result saves tokens on later requests, but a re-fetch can add an inference request and return the removed content to subsequent contexts. {In other words, the agent will issue the same tool call again}. The harness estimates both effects in the same measure, context tokens summed across requests, and masks a result when
\begin{equation}
(s-b)\,\bar L > p\,\bigl(c+s\,\max(0,\bar L-d)\bigr).
\label{eq:price}
\end{equation}
Here $s$ is the tool result's length, $b$ is the placeholder's length, and $c$ is the session's current context charge in token-equivalent units, including the state overhead described in \S\ref{sec:impl}. $\bar L$ estimates the number of requests remaining, $p$ is the probability of re-fetching the same tool result after masking, and $d$ is the mean re-fetch delay measured in the number of intervening requests.

The left side estimates savings across the remaining requests. The right side charges for one additional request at the current context size and for retaining the recovered result in later contexts. The rule therefore accounts for both the result's reuse and the session in which recovery occurs. A larger current context makes recovery more expensive. The rule adapts cost-aware caching~\citep{gdsize} to recovery through an agent's tool calls. Its effect on task outcomes is evaluated in \S\ref{sec:eval-quality}.

\textbf{\ding{183} The re-fetch probability.}
The probability $p$ is learned offline from sessions of the target model. Features use only information available when the harness constructs a plan. They describe the tool call's kind, whether it failed or has since been repeated, and the result's length, age, whether a newer result from the same tool call exists, and whether a referenced file has been edited. A separate indicator $r$ records whether the result itself recovered previously masked information. With $x$ denoting the other features,
\begin{equation}
p=\sigma\bigl(\beta_0+\beta_1 w^{\top}x+\beta_2 r\bigr),
\label{eq:p}
\end{equation}
where $\sigma$ is the logistic function.

Training consists of two stages. An $L_2$-regularized logistic regression fits $w$ from uncompacted sessions, labeling older results at sampled requests by whether the agent later fetches the same content. These labels can understate recovery after masking because the content remains visible. Sessions masking every older result at sampled requests then fit $\beta_0$, $\beta_1$, and $\beta_2$ and provide the tool-specific re-fetch delay $d$. Counting all observed re-fetches, including those that might occur without masking, biases this cost component toward retention. Appendix~\ref{app:price} gives sampling and validation details.

{The pricing model evaluates each tool result in the context of its own session. A plan never edits the system prompt, which sessions often share. Sessions forked from a common history also share tool results. While another session retains a shared result in its cache, the engine denies a compaction plan that masks it (\S\ref{sec:design-ebc}). Consequently, the projected memory savings accounted for by admission control does not materialize. In our experiments, every replayed session has its own synthetic tokens, so sessions share no cached state of tool results. Pricing tool results shared among sessions is necessary for systems with complex agent behaviors like replication. We leave this for future work. }

\begin{figure}[t]\centering
\includegraphics[width=\linewidth]{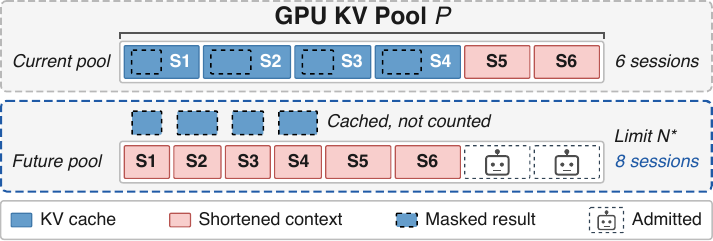}
\caption{Compaction-aware admission. Idle sessions S1--S4 are budgeted at their planned compacted footprints, while queued and running requests S5 and S6 are charged at their full footprints. Pending removals can remain resident until reclaimed. $P$ is the cache-pool capacity and $N^{*}$ is the resulting admission limit.}
\label{fig:admission}
\end{figure}

\subsection{Compaction-Aware Admission}
\label{sec:design-door}

This module addresses Challenge~3 (\S\ref{sec:motiv-admission}): use context reductions to increase concurrency as sessions grow and shrink. Accounting only for current footprints overlooks pending reductions. \sys{} instead budgets each idle session at its planned compacted footprint, while charging queued and running requests at their full footprints.

\textbf{\ding{182} The admission budget.}
Every second, \sys{} estimates the number of live sessions supported by the pool:
\begin{equation}
N^{*} = I + \frac{P-I\,\bar v_F}{\bar r_{\mathrm{act}}},
\label{eq:door}
\end{equation}
where $P$ is the cache-pool capacity, $I$ is the number of idle sessions, and $\bar v_F$ is their mean planned compacted footprint, $\bar r_{\mathrm{act}}$ is the mean full footprint of queued and running requests. All footprints use consistent cache-unit accounting, including model-state overhead (\S\ref{sec:impl}).

The term $I\bar v_F$ budgets the idle sessions after their planned reductions. The remaining capacity budgets requests at the current mean footprint, and adding \(I\) yields the upper bound on the total number of live sessions  (Figure~\ref{fig:admission}). \sys{} admits the next session only when $N+1\leq\lfloor N^{*}\rfloor$, where $N$ is the live count. At each update, the limit in force is also capped at one more than the live count at that update. This limits net growth to one session per second, while allowing departures to be replaced whenever the admission test permits.

\textbf{\ding{183} Why admission and compaction are coupled.}
The budget can admit more sessions than their current idle caches would accommodate.
These caches remain reclaimable, and eligible compaction reduces the footprint rebuilt on return and charged at later updates.

Planned savings are not yet available memory. The engine still allocates and reclaims caches when scheduling. $N^{*}$ is an admission-time estimate, not a maintained bound. Context growth or transitions between idle and active states can lower it, and \sys{} does not revoke admission.

The policy depends on compaction for lasting relief after reconstruction. Plans with little further reduction provide less relief, and disabling compaction can restore all-cold episodes (Appendix~\ref{app:door-other}). Updating the budget from pool capacity and session footprints adapts concurrency without a manually tuned cap per pool or model (\S\ref{sec:eval-load}, \S\ref{sec:eval-where}).

\subsection{Compaction-Aware Eviction}
\label{sec:design-evict}

This module complements admission in addressing Challenge~3. Evicting a cache releases memory immediately and can enable its session to resume with a smaller context at the next prefix lookup. \sys{} uses each idle session's compaction plan to estimate its reconstruction cost and subsequent memory footprint, then selects sessions for eviction (\S\ref{sec:design-overview}).

\textbf{\ding{182} The order.}
When memory must be reclaimed, \sys{} ranks caches of idle sessions by estimated memory savings over time per token re-prefilled. It evicts the cache with the highest score of
\begin{equation}
\frac{v\,R(a)+\Delta \cdot T}{c-\Delta},
\label{eq:evict}
\end{equation}
{where $v$ is the memory released by evicting the cache}, $c$ is the known context size, and $\Delta$ is the plan's net reduction after inserting placeholders, expressed in compatible token-equivalent units, $R(a)$ is the estimated remaining tool execution time, given an elapsed execution time of $a$.

The numerator captures two benefits. Reclaiming the cache frees $v$ until the session returns, contributing $vR(a)$. Applying the plan on return reduces subsequent memory demand by $\Delta$ over an estimated horizon $T$, contributing $\Delta \cdot T$. The denominator estimates the tokens needed to reconstruct the compacted existing context. Thus, the score accounts for what the victim will rebuild and what its eviction releases. All else equal, it favors larger planned reductions and longer benefit horizons. Caches of sessions whose next requests are already queued are considered after all idle sessions have been evicted.

\textbf{\ding{183} Inputs.}
The engine tracks $v$, $c$, $a$, and the number $j$ of requests each session has sent. {It counts toward $v$ only the cache units held exclusively by the session, since units shared with other sessions remain resident after its eviction.} Residual tool time $R(a)$ is estimated from intervals between a request's completion and its session's next arrival. The harness reports $\Delta$ when it prepares the plan, before the session returns (\S\ref{sec:design-ebc}).

The benefit horizon is estimated as $T=\tau\min(\bar L_j,1/\phi)$. Here $\bar L_j$ estimates the requests remaining after a session has sent $j$ requests. The fraction $\phi$ of returning requests whose caches were lost estimates how frequently another compaction opportunity arises. The horizon ends at the earlier of session completion and the next estimated loss, which would permit compaction without reclaiming this cache now.

We estimate the mean session cycle time as $\tau=N/q$, where $q$ is request throughput over the past 60 s. This uses Little's law~\citep{little1961} as a steady-state approximation. The loss fraction is measured over the same window, and $1/\phi$ approximates the requests until another loss under a stable loss rate. Appendix~\ref{app:evict} details the evaluation.

\section{Implementation}
\label{sec:impl}

We implement \sys{} on vLLM~\citep{vllm} and its prefix caching. The engine applies plans: about 440 lines in three modules of vLLM's prefix-cache manager, on top of the session-based retention of \S\ref{sec:design-overview} (about 1{,}800 lines), with the scheduler unchanged. The harness computes the plans and runs admission.

\noindent\textbf{Engine.} The models interleave attention with Gated DeltaNet layers~\citep{gdn,qwen35}. Cache units contain 528 tokens on Qwen3.5-9B and 784 on Qwen3.5-27B. Each session's cache entry holds its prompt's attention KV and the recurrent state at the last unit boundary. The engine applies a plan only when the full prompt's reusable prefix ends at or before the start of the unit containing the first masked token. It then replaces the prompt tokens and cache-unit hashes before allocating memory. Porting this mechanism requires a side-effect-free prefix lookup for queued requests, prompt replacement before the first allocation, and an output flag reporting whether the plan was applied.

\noindent\textbf{Harness.} The harness sends the plan as kept token ranges and placeholder tokens in the request's extra arguments. The engine reports whether it applied the plan and, if so, the compacted prompt's length and hash. The harness adopts the compacted history only if both match its own reconstruction.

\noindent\textbf{Pricing.}
We fit the pricing policy for different models and evaluate it in the task-quality study (\S\ref{sec:eval-quality}). The pricing policy uses a fixed 12-token placeholder. The context charge $c$ in Eq.~\eqref{eq:price} is the last request's prompt length plus the token-equivalent charge for recurrent state. For Qwen3.5-27B, $\bar L$ is 52 requests and $d$ ranges from 8 to 29 requests across tool-call kinds. The fit uses 145 sessions without compaction and 30 with every older result masked (Appendix~\ref{app:price}).

\noindent\textbf{Admission.} The harness evaluates Eq.~\eqref{eq:door} every second, in cache units. An idle session is charged for its projected post-compaction prompt footprint plus three units for recurrent state, one per group of recurrent layers. A queued or running request is charged for its prompt and output plus six units, covering a working and a saved state per group. The full-prompt charge remains until completion, when the harness learns whether the plan was applied. In the replays, output charges are determined by the recorded output lengths, while initial mean memory footprints are derived from the session library.

\begin{figure*}[t]
\centering
\includegraphics[width=\textwidth]{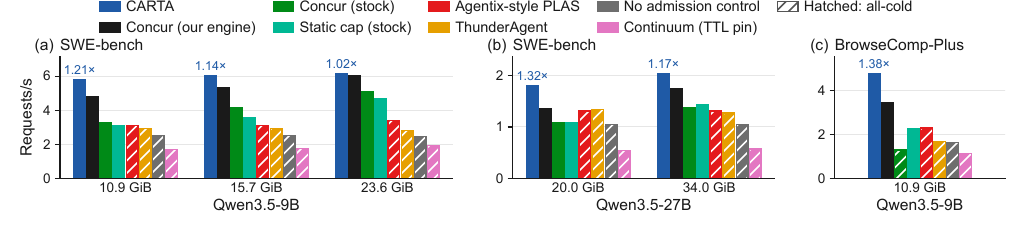}
\caption{Serving throughput across models, memory pools and workloads. Baselines use their best tested admission settings, while \sys{} requires no manually tuned concurrency cap. Ratios above \sys{} bars compare it with Concur on the same engine. Hatching marks all-cold runs. Appendix~\ref{app:metrics} specifies the aggregation used in this figure. Appendix~\ref{app:heldout} reports the five-paired-seed SWE-bench comparison.}
\label{fig:eval-main}
\end{figure*}

\noindent\textbf{Overheads.}
A compaction plan adds 0.9 KB to a request on average. Measured offline, constructing a plan with pricing takes 1.1 ms on average, and the engine reads it in 30 \textmu s. The engine performs 1.1--1.2 prefix lookups per request with a plan on average before allocating memory. On a switch, it rebuilds the prompt and its hash in under 0.1 ms.

\vspace{-0.1in}
\section{Evaluation} \label{sec:eval}

We evaluate \sys{}'s serving performance, the contributions of its mechanisms, and the effects of compaction on agent behavior. Our evaluation answers four questions:
\begin{itemize}
\item \textbf{Serving benefit.} Does \sys{} improve request throughput and session completion under GPU memory constraints across models, hardware and workloads (\S\ref{sec:eval-e2e})?
\item \textbf{Behavior under load.} Can \sys{} sustain throughput as the session arrival rate increases without entering the eviction--recomputation cycle (\S\ref{sec:eval-load})?
\item \textbf{Where do the gains come from?} How do compaction and admission work together to increase concurrency while limiting recomputation, and what does compaction-aware eviction add (\S\ref{sec:eval-where})?
\item \textbf{Compaction cost and task quality.} How do compaction methods compare in serving cost and agent outcomes, and how does re-fetch-aware pricing balance context reduction against additional agent work (\S\ref{sec:eval-compaction})?
\end{itemize}

\begin{figure*}[t]
\centering
\includegraphics[width=\textwidth]{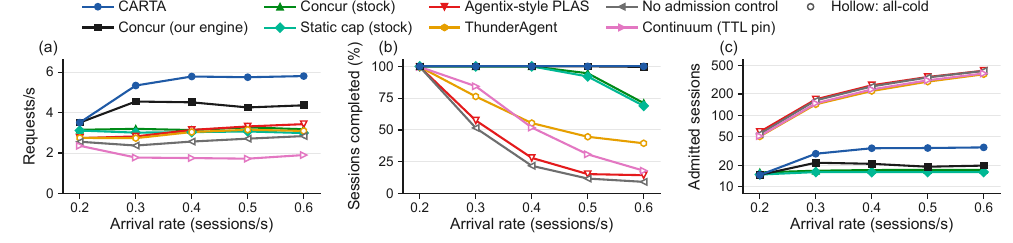}
\caption{Throughput under load on Qwen3.5-9B at 10.9 GiB, averaged over two seeds. \sys{} sustains throughput as the arrival rate increases and limits its live-session count. The evaluated ThunderAgent, Continuum, PLAS and uncontrolled-vLLM configurations admit hundreds of sessions and enter all-cold episodes. Hollow markers denote all-cold runs.}
\label{fig:eval-load}
\end{figure*}

\subsection{Setup}
\label{sec:eval-setup}

\noindent\textbf{Models and hardware.} We serve Qwen3.5-9B and Qwen3.5-27B~\citep{qwen35} on one NVIDIA RTX PRO 6000 Blackwell GPU (96 GB) per run. For the 27B model, we use the full available cache pool of 34.0 GiB and a smaller 20.0 GiB pool. For the 9B model, we restrict its available 67 GiB pool to 10.9, 15.7 and 23.6 GiB to vary memory pressure. Additional runs use an RTX PRO 5000 Blackwell with 48 GB (\S\ref{sec:eval-e2e}).

\noindent\textbf{Workloads and replay.}
We use GPU replays with fixed agent trajectories to measure serving performance as in MORI~\citep{mori}. The default \emph{base library} contains prefixes of 119 mini-SWE-agent trajectories on SWE-bench tasks, averaging 17 requests per session~\citep{miniswe,swebench}. A second library provides \emph{long sessions} from 119 trajectories, averaging 39 requests and truncated before a prompt exceeds 38K tokens. Unless otherwise noted, sessions arrive as a Poisson process at 0.40 per second for 1,200 s. Runs end when all sessions finish or at 2,400 s. Methods receive the same session sequence, arrivals and recorded tool durations. Replay tokens preserve recorded request lengths and tool-result structure, while future requests remain fixed. These replays measure serving cost without modeling changes in agent behavior.

\noindent\textbf{Baselines.} On stock vLLM, we evaluate a static admission cap, Concur~\citep{concur}, ThunderAgent~\citep{thunderagent}, Continuum's TTL pin~\citep{continuum}, Agentix-style program-level attained-service priority (PLAS)~\citep{autellix}, and no admission control. Concur also runs on our engine to separate the benefit of \sys{}'s compaction and admission from that of the retention substrate. Admission settings follow the selection procedure in Appendix~\ref{app:metrics}. Concur at 27B/20.0 GiB reuses its 34.0 GiB setting. Continuum uses its released TTL, and uncontrolled vLLM uses its defaults. ThunderAgent is a port of its released scheduler. Concur, Continuum's TTL pin and PLAS are our implementations.

\noindent\textbf{Metrics and replication.} Request throughput counts agent requests completed from 300 to 1,200 s, divided by 900 s. Cohort completion counts sessions arriving from 300 to 900 s that finish within the run, reported as a fraction or normalized to 246 sessions. Running-request memory excludes evictable idle prefixes. Appendix~\ref{app:metrics} specifies the seeds and aggregation for each experiment and defines all-cold episodes.

\subsection{Serving Throughput}
\label{sec:eval-e2e}

Across five paired seeds, \sys{} improves mean request throughput over Concur on the same engine by 24\% and 14\% on Qwen3.5-9B at 10.9 and 15.7 GiB, and by 32\% and 17\% on Qwen3.5-27B at 20.0 and 34.0 GiB (Appendix~\ref{app:heldout}). At the larger 23.6 GiB pool on the 9B model, the gain falls to 3\%. These same-engine comparisons show the benefit of combining prefix-preserving compaction with compaction-aware admission beyond the shared retention substrate.

Figure~\ref{fig:eval-main} compares the evaluated configurations. In the 9B model at 10.9 GiB run shown, \sys{} serves 5.82 requests per second, compared with 4.80 for Concur on our engine and 3.25 for the best baseline on stock vLLM. These correspond to gains of 1.21$\times$ and 1.79$\times$. Both same-engine systems complete the scored cohort, while \sys{} finishes all 485 arrivals in the run after 1,647 s, compared with 1,945 s for Concur (Appendix~\ref{app:load}). On the 27B model at 34.0 GiB, \sys{} serves 1.17$\times$ Concur on our engine and 1.42$\times$ the best stock-vLLM baseline and completes the most sessions. Table~\ref{tab:b40-main} in Appendix~\ref{app:e2e} gives the full results.

Our evaluated ThunderAgent, Continuum, PLAS and uncontrolled-vLLM configurations enter all-cold episodes at every tested pool. \sys{} serves 1.8--3.4$\times$ their requests per second on 9B model and 1.3--3.6$\times$ on 27B model. Their normalized completion counts are 52--159 of 246 on 9B model and at most 26 on 27B model. Thus, the request-throughput comparison is accompanied by a substantial difference in the number of sessions completed within the run.

\noindent\textbf{Different hardware.} On an NVIDIA RTX PRO 5000 Blackwell, with half the memory and half the power limit of our main GPU, \sys{} completes the scored cohort at each of the three 9B pools and serves 1.24--1.63$\times$ the best stock-vLLM baseline. The gains over Concur on the same engine are 1.03--1.12$\times$ in these runs (Appendix~\ref{app:second-gpu}).

\noindent\textbf{Different workload.} We also replay BrowseComp-Plus search-agent trajectories~\citep{browsecompplus} on the 9B model at 10.9 GiB. Each search adds about 3.0K tokens. These replays use the workload's context growth and the SWE-bench tool-time trace (Appendix~\ref{app:bcp}). On held-out arrival seeds, \sys{} admits about 29 sessions compared with 14 without compaction and improves throughput by 30\% over the best static cap without compaction and 32\% over Concur on our engine. Figure~\ref{fig:eval-main}c shows the setting-selection runs, whose corresponding gains are 34\% and 38\%.

\subsection{Throughput Under Load}
\label{sec:eval-load}

\sys{} sustains throughput as the offered arrival rate increases (Figure~\ref{fig:eval-load}). At 0.20 sessions per second, both systems on our engine serve the offered load. From 0.30 onward, \sys{} serves 5.3--5.8 requests per second. It admits about 15 sessions at 0.20 and settles near 35 at arrival rates of 0.40 or more. Concur on our engine stays near 20 sessions and 4.3--4.5 requests per second. The higher throughput therefore accompanies a larger controlled population of sessions, without continued growth in the admitted count.

The stock static cap and Concur hold 16--17 sessions and serve about 3 requests per second. At 0.60 sessions per second they complete 69\% and 71\% of the scored cohort, compared with 100\% for both \sys{} and Concur on our engine and 9--39\% for the four all-cold configurations.

\subsection{Where the Gain Comes From}
\label{sec:eval-where}

\begin{table}[t]
\centering
\footnotesize
\setlength{\tabcolsep}{3pt}
\caption{Concurrency and cache use on Qwen3.5-9B at 10.9 GiB and 0.40 arrivals per second, averaged over two
seeds. Running memory is the share of the pool held by running requests and excludes evictable idle prefixes. Cold returns have less than 5\% of their prompt cached.}
\label{tab:eval-memory-main}
\begin{tabular}{@{}lrrrr@{}}
\toprule
Method &
\shortstack{Live\\sessions} &
\shortstack{Running\\memory (\%)} &
\shortstack{Cold\\returns (\%)} &
Req./s \\
\midrule
Concur, stock      & 17.1 & 39 & 14.8 & 3.14 \\
Concur, our engine & 20.9 & 56 &  0.0 & 4.51 \\
\sys{}            & 34.6 & 88 &  5.7 & 5.78 \\
\bottomrule
\end{tabular}
\end{table}

\noindent\textbf{More concurrency with limited recomputation.} Table~\ref{tab:eval-memory-main} shows that \sys{} supports
more live sessions and devotes more of the pool to running requests than Concur on the same engine. Despite some cold returns, it serves 5.78 requests per second against 4.51. Appendix~\ref{app:load} provides the full comparison and representative time traces.

\noindent\textbf{Compaction preserves reusable prefixes.} In the long-session runs, 54\% of switches preserve a surviving prefix and 5\% follow cache loss after the request has arrived. The latter includes 1.4\% of all switches that follow more than one prefix lookup (Appendix~\ref{app:metrics-serving}). These observations support checking eligibility inside the engine, including while a request waits in the queue. The prefix check ensures that applying a plan discards no reusable cached tokens.

\noindent\textbf{Admission adapts to the pool.} Without tuning a cap for each pool, \sys{} increases its mean live-session count from 35.7 to 58.9 as the 9B pool grows from 10.9 to 23.6 GiB. At the larger pools, the admission queue is sometimes empty, so arrivals limit throughput during those periods. On the 27B model, the mean count increases from 27.8 to 44.9 as the pool grows from 20.0 to 34.0 GiB, and the admission queue remains nonempty.

\begin{figure*}[t]
\centering
\includegraphics[width=\textwidth]{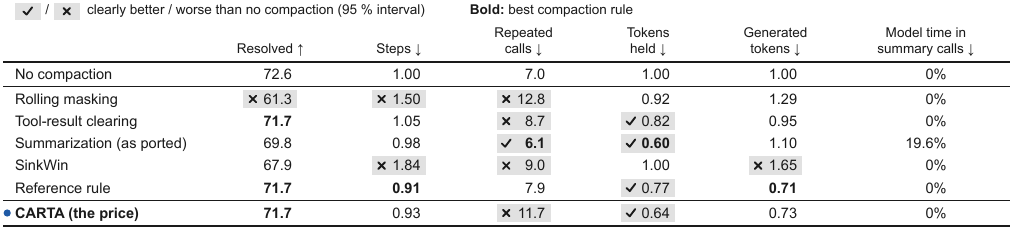}
\caption{Task quality and model work on Qwen3.5-27B, which continues 106 recorded states of 49 SWE-bench Verified tasks. Among the compaction rules with the highest resolve rate, \sys{} holds the fewest tokens. Summarization's results describe our port (Appendix~\ref{app:metrics-quality}).}
\label{fig:eval-quality}
\end{figure*}

\begin{figure}[t]
\centering
\includegraphics[width=\linewidth]{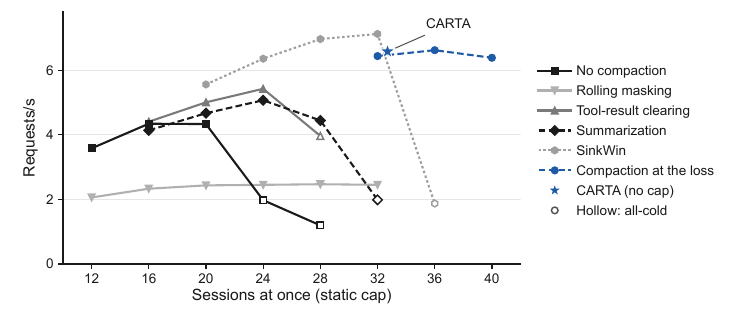}
\caption{Compaction changes the efficient concurrency range. Curves vary the static admission cap, while the \sys{} star marks adaptive admission at its mean live-session count. \sys{} reaches the high-throughput range of prefix-preserving compaction without selecting a cap offline. Long sessions at 10.9 GiB, averaged over two seeds. Hollow markers indicate all-cold episodes in both runs.}
\label{fig:app-capcurve}
\end{figure}

\noindent\textbf{Compaction changes the efficient  concurrency range.} Adding \sys{}'s compaction to Concur does not improve throughput in the configuration of Figure~\ref{fig:motiv-both}, where admission remains near its previous level. To examine how compaction changes the concurrency that the server can sustain, Figure~\ref{fig:app-capcurve} varies the static admission cap for each compaction method. On long sessions, prefix-preserving compaction sustains 6.4--6.6 requests per second at caps of 32--40. \sys{} reaches this range without selecting a cap offline, serving 6.58 requests per second with 32.7 live sessions on average. Without compaction, or with clearing or summarization, throughput peaks at a smaller cap and then falls.

Conversely, the admission policy depends on context reductions that remain effective under memory pressure. In a separate experiment on the RTX PRO 5000 with long sessions, using the limit without compaction, with clearing or with summarization produces all-cold episodes and serves 1.03--1.65 requests per second, against \sys{}'s 4.30. These methods do not tie context reduction to cache loss, so a returning request can reconstruct the same large footprint.
SinkWin also avoids the loss loop by bounding each session's KV cache and serves 4.55 requests per second in this experiment (Appendix~\ref{app:door-other}). Section~\ref{sec:eval-quality} separately examines its effect on agent steps and task outcomes. Together, these results show that admission must exploit the capacity created by smaller contexts, while compaction must keep context growth manageable under memory pressure.

\noindent\textbf{Compaction-aware eviction.} We evaluate the eviction module separately with a timing model whose LRU throughput is within 1.4\% of the GPU measurements in five comparisons. Averaged over six seeds, the policy improves throughput over LRU by 1.6\% on the base library and 2.1\% on long sessions at 10.9 GiB. With longer tool execution duration or a larger pool, more idle caches compete for eviction and gains range from 1.7\% to 5.5\%. Removing the future-savings term involving $T$ reduces the gains over LRU to 0.8--2.5\%, while ignoring the planned reduction $\Delta$ provides no consistent gain. A simpler largest-plan policy achieves higher throughput in some extended-tool-time scenarios, but incurs more re-prefill. Appendix~\ref{app:evict} reports all configurations and ablations.

\subsection{Compaction Cost and Task Quality}
\label{sec:eval-compaction}
\label{sec:eval-quality}

We compare \sys{}'s compaction with three methods used by agent systems and one KV-cache eviction policy: rolling observation masking~\citep{sweagent,lindenbauer}, tool-result clearing~\citep{claudedocs}, summarization~\citep{lindenbauer}, and SinkWin, which keeps only the first cache units and a recent window of each session's KV cache~\citep{streamingllm}.

\noindent\textbf{Serving cost.} Figure~\ref{fig:app-capcurve} compares baselines at their best tested static caps on our engine with long sessions, while \sys{} uses its own admission. Appendix~\ref{app:metrics-serving} reports additional costs, with rolling masking {at its best static cap of 28} and the reference rule under \sys{}'s limit. \sys{} serves 1.21$\times$ the requests per second of clearing and 1.30$\times$ those of summarization. Each lost cache costs 4.7K tokens of re-prefill, against 10.5K for summarization. Sessions spend 5.8\% of their time waiting for summary calls, which account for a fifth of all prefill. Yet \sys{} and summarization remove similar shares of history, 34\% and 30\%, showing that throughput depends on the cost of removal as well as its extent.

Rolling masking serves less than no compaction because its rewrites make 71\% of returning requests cold. SinkWin avoids cache losses and serves 6.96 requests per second against \sys{}'s 6.58, but causes more steps in the separate task-quality study. Appendices~\ref{app:metrics-serving} and~\ref{app:compaction-systems} provide detailed measurements.

\noindent\textbf{Task quality.} To measure the effect of result selection on agent behavior, the 27B model continues 106 states, or \emph{forks}, from recorded trajectories of 49 SWE-bench Verified tasks~\citep{swebenchverified}. Each rule continues the same forks, and SWE-bench's tests determine whether the final patch resolves the task. A reference rule masks older tool results until half of their tokens are removed. The price and reference rule compact at the fork and at sampled later requests, averaging 7.0 and 5.9 compactions per continuation. Other rules use their own triggers. These experiments evaluate agent behavior separately from the engine's cache-dependent compaction timing.

Across all 106 forks, the price, clearing and the reference rule each resolve 71.7\%, compared with 72.6\% without compaction and 61.3\% under rolling masking (Figure~\ref{fig:eval-quality}). The price's resolution difference is $-0.9$ percentage points with a 95\% interval of $[-9.3,+6.6]$. Its cumulative context ratio is 0.64, compared with 0.77 for the reference rule and 0.82 for clearing. This metric sums prompt and recurrent-state charges over a continuation's requests and reports the geometric mean of paired ratios to no compaction (Appendix~\ref{app:metrics-quality}).

Rolling masking and SinkWin increase total steps to 1.50$\times$ and 1.84$\times$ those without compaction. Their cumulative context ratios are 0.92 and 1.00, showing how additional steps can offset smaller per-request contexts. The SinkWin measure counts only retained KV tokens. This supports selecting tool  results by their expected cost over the continuation, rather than only by the immediate reduction.

The pooled study includes 36 forks whose continuations contributed to fitting. On the 70 forks outside the fit, the price resolves 68.6\% against 72.9\% without compaction, a difference of $-4.3$ points with a 95\% interval of $[-13.0,+3.6]$, and has a cumulative context ratio of 0.68 (Appendix~\ref{app:price}). The quality intervals do not establish equivalence to no compaction.

\noindent\textbf{What the price model masks.} Leave-one-fork-out refitting of both prediction stages gives an AUC of 0.87 and a predicted-to-observed re-fetch count ratio of 0.98. Leaving out whole tasks gives similar ranking and calibration. On the 70 continuations outside the fit, observed re-fetches are 0.92 of those predicted, with a 95\% interval of $[0.75,1.10]$.

The price model mainly retains short results. Applied offline to the uncompacted 27B sessions, it removes 98\% of the tokens removed by masking every older result, while reducing predicted re-fetches from 13.4 to 8.4 per session. This illustrates how selected tool results can be retained at a small context cost. Appendix~\ref{app:price} provides the calibration plots, retention patterns and fitting details.

\section{Related Work}
\label{sec:related}

\noindent\textbf{Agent serving and admission control.}
Agent-serving systems schedule calls using application dependencies and program structure~\citep{parrot,mars,autellix,thunderagent}. Concur controls concurrency through cache feedback~\citep{concur}, while TAO uses tool readiness and token footprints for admission and placement~\citep{tao}. Working-set admission addresses thrashing~\citep{denning,denning1968thrashing,denning1976optimal}, and recent systems study admission, pausing and load shedding for LLM and agent workloads~\citep{ao2026congestion,kairos,misat,basin,bursts,robotfleet}. \sys{} budgets idle sessions at their planned compacted footprints to increase concurrency within the same memory budget.

\noindent\textbf{Runtime context reduction.}
Contexture removes superseded tool outputs using cache residency, preserving prefixes or permitting bounded invalidation under pressure without changing the scheduler~\citep{contexture}. Aggron triggers summarization from queue state and overlaps it with request-admission waits~\citep{aggron}. \sys{} uses pending logical reductions to guide live-session admission and cache eviction. The engine applies fixed-placeholder plans only when all reusable cached tokens survive, and the harness commits the same history.

\noindent\textbf{Context management in agent harnesses.}
Harnesses shorten histories through masking, clearing or summarization~\citep{sweagent,lindenbauer,claudedocs,openhands}. ARC and ReFold support content recovery, and ReFold limits prefix rewrites through chunked rendering~\citep{arcrecall,refold}. ReCAP compacts at cold user-request boundaries after cache expiry or eviction~\citep{recap}. Expiry-aware policies and coding-agent traces also emphasize prefix reuse~\citep{openclawpruning,claudedocs,copilottraces}. \sys{} prices removals by cumulative context savings and re-fetch costs learned from the model's sessions, and checks eligibility inside the engine, including after queueing.

\noindent\textbf{Cache retention and offloading.}
InferCept chooses retention, discard or swap~\citep{infercept}. Other systems guide retention and prefetching by tool timing, workflows, queues or predicted invocations~\citep{continuum,kvflow,peek,cachewise,pbkv}, while Penelope reclaims unshared history from its beginning~\citep{penelope}. Stateful systems manage caches across memory tiers~\citep{pensieve,cachedattention,mooncake,lmcache}, and MORI and EfficientAgent adapt offloading to agent activity and cache demand~\citep{mori,efficientagent}. Lower-precision copies reduce storage costs~\citep{kvresidency}. KVTether and Evolving Infra identify obsolete cached state from harness metadata~\citep{kvtether,evolvinginfra}. \sys{} weighs immediate release and subsequent compaction savings against the cost of rebuilding the smaller context.

\noindent\textbf{KV-cache compression and editing.}
KV-cache methods retain selected entries~\citep{streamingllm,h2o,snapkv}, including through online agent compaction~\citep{onlinekvcompact}. Tangram reserves compressed footprints at request admission~\citep{tangram}, while EVICPRESS jointly selects compression and storage placement~\citep{evicpress}. Leyline and AKV expose cached-span editing~\citep{leyline,akv}. \sys{} plans logical-history reductions for session admission and eviction using agent-visible placeholders, without in-place KV editing.

\noindent\textbf{Prefix caching for hybrid models.}
Marconi, vLLM and Jenga improve state retention and memory management for hybrid models~\citep{marconi,vllm,jenga}. HiState and SuffixReplay improve reuse through hierarchical checkpoints and approximate state reconstruction~\citep{histate,suffixreplay}. \sys{} reduces logical context only when the rewrite preserves reusable state, including surviving partial prefixes.

\section{Conclusion and Future Work}
\label{sec:conclusion}

\sys{} coordinates session admission, context compaction, and cache eviction for batch LLM agent serving under a fixed GPU memory budget. Its key idea is to use planned context reductions to guide admission and eviction before compaction occurs. Its tool result masking and session eviction policies systematically account for both immediate and long-term trade-offs between memory savings and computational costs across cache eviction, session reactivation and  context reconstruction. It employs  predictive mechanisms to guide decision-making while ensuring consistency between harness-level planning and engine-level runtime execution. Furthermore, its  masking-based compaction incurs minimal computational overhead while preserving the benefits of prefix caching. Implemented on vLLM, its coordinated admission, compaction and eviction improve request throughput by 14--32\% over Concur on the same engine in memory-constrained GPU replays.
{These results were obtained on a single serving engine with session-specific tool-result histories. Future work will extend this coordination to shared histories and multiple engines, accounting for shared cache ownership and state-transfer costs when deciding which histories to shorten and where to serve each session.
}

\bibliographystyle{plainnat}
\bibliography{references}

\clearpage
\raggedbottom
\appendix
\section{Experimental Setup}
\label{app:setup}

This appendix completes the setup of the GPU replays (\S\ref{sec:background}, \S\ref{sec:eval-setup}).

\paragraph{Models and engines.}
We serve Qwen3.5-9B (8 attention and 24 Gated DeltaNet layers) and Qwen3.5-27B (16 attention and 48 Gated DeltaNet layers) on one NVIDIA RTX PRO 6000 Blackwell GPU per run.
The runs of Appendices~\ref{app:second-gpu} and~\ref{app:door-other} use one NVIDIA RTX PRO 5000 Blackwell instead.
Unless stated otherwise, the 9B model's cache pool is 10.9\,GiB.
Stock vLLM and our engine are both based on vLLM~0.22.1rc1.dev327 with prefix caching.

\paragraph{Session libraries.}
The \emph{base library} holds the first requests of 119 mini-SWE-agent trajectories on SWE-bench Verified tasks from public runs of three API models.
Its sessions average 17.1 requests (at most 30) and a 13.0K-token final context.
The \emph{long sessions} replay a second library of 119 complete trajectories.
A long session ends before any request that would pass 38{,}000 tokens; this limit shortens 10 sessions.
Long sessions average 39.1 requests (at most 110).
Tool results make up 63\% of the final context on the base library and 68\% on long sessions.
Replayed sessions keep the recorded number of requests and the length of every prompt part and tool result under the Qwen3.5 default chat template.

\paragraph{Tool times and arrivals.}
Tool times come from 59{,}535 mini-SWE-agent tool calls.
Each session replays the consecutive tool times of one public trajectory.
A tool time runs from the receipt of a response to the start of the next request.
The trajectories record request starts in whole seconds, so each recorded tool time is up to a second short.
Of the recorded tool times, 53\% are zero and 88\% less than a second, and about one in a hundred lasts longer than 30\,s.

Sessions arrive as a Poisson process during the first 1{,}200\,s of a run, at 0.40 per second unless stated otherwise, and cycle through the library in a fixed order.
A run ends once every session has finished or at 2{,}400\,s.

\paragraph{Compaction methods.}
Rolling masking is SWE-agent's history processor~\citep{sweagent} in the configuration released by \citet{lindenbauer}.
Clearing replaces every tool result but the last three with a note once the prompt exceeds 20K tokens.
This rule takes the Claude API's documented defaults (100K tokens, the last three kept) and scales the threshold to the 40K-token context limit of our 9B runs~\citep{claudedocs}.

Summarization also uses the configuration released by \citet{lindenbauer}.
Before a session's 31st, 52nd, 73rd, \ldots\ request, a blocking summary call by the same model replaces the 21 oldest unsummarized requests with a summary, and the last 10 stay.
SinkWin keeps the first 6 cache units of the attention layers' KV cache and a window over the last 12, evicts the units in between at every engine step, and keeps the recurrent state whole.

\paragraph{\sys{}'s configuration and overhead.}
Apart from the fit of the price on different models (Appendix~\ref{app:price}), \sys{} runs with one configuration at every pool and on both models.
Beyond the overheads of \S\ref{sec:impl}, a plan adds at most 6.7\,KB to a request, about 83 bytes per masked result.
With the price, the harness computes the plan of a session with 491 older results in 42\,ms.

\section{Metrics and Aggregation}
\label{app:metrics}

This appendix defines the metrics shared by the GPU replays, the procedure that selects admission settings, and the seeds and aggregation behind the reported results (\S\ref{sec:eval-setup}).

\subsection{Replay Metrics}
\label{app:metrics-systems}

\paragraph{Throughput and completion.}
\emph{Request throughput}, in requests per second, counts the agent requests that finish between 300\,s and 1{,}200\,s, divided by 900\,s.
\emph{Cohort completion} counts the sessions of the scored cohort, those arriving between 300\,s and 900\,s, that finish within the run, as a share of the cohort or as a count scaled to a cohort of 246.

\paragraph{Concurrency and memory.}
\emph{Live sessions} is the mean number of sessions admitted at a time (\S\ref{sec:background}).
\emph{Running-request memory} is vLLM's KV cache usage: the share of the pool that running requests hold, excluding the evictable prefixes cached for idle sessions.

\paragraph{Cold returns and all-cold runs.}
A returning request is a \emph{cold return} if less than 5\% of its prompt is cached.
An \emph{all-cold episode} starts once the share of cold returns in the past minute has been at least 80\% for two minutes and ends when this share falls to 20\%.
A run is \emph{all-cold} when an all-cold episode starts before 1{,}500\,s.
A throughput value is marked $^{\dagger}$ when every run behind it is all-cold.
For rolling masking, clearing and summarization, whose own rewrites also break caches, the all-cold test counts only caches lost in the pool, both for the mark and in the selection of settings (Appendix~\ref{app:metrics-select}).

\paragraph{Lost caches and prefill.}
\emph{Lost caches} count the returning requests that are cold because the engine evicted the cache of their previous request.
A request does not count if the compaction method rewrote its prompt while the previous request's cache was still in the pool.
\emph{Re-prefill per lost cache} is the mean number of tokens that a request with a lost cache prefills beyond its new tokens.
\emph{Prefill per request} counts the tokens prefilled per request, both new and recomputed.

\subsection{Selecting Admission Settings}
\label{app:metrics-select}

\paragraph{Procedure.}
A method with an admission setting runs at the setting with the highest request throughput, taken as the mean over the setting-selection seeds.
Only settings without an all-cold run compete, unless every setting is all-cold.
Two throughput values within 2.5\% of each other count as a tie.
Among settings that tie with the highest throughput, the one with higher cohort completion wins, and then the one with the smaller cap.

\paragraph{Run-to-run variation.}
Every configuration of Table~\ref{tab:b40-main} that we ran twice with the same seed on the RTX PRO 6000 stayed within the 2.5\% tie band: \sys{}'s two runs differ by 0.1\%, and Concur's on our engine by 0.2\% and 2.1\%.

\paragraph{Candidate settings.}
For the 9B results of Table~\ref{tab:b40-main}, each baseline runs at the setting that the procedure chooses without its tie band.
The candidate static caps are \{12, 16, 20, 24\} / \{12, 16, 24, 28, 36\} / \{20, 24, 36, 44, 52\} at the three 9B pools.
The other candidates are six Concur configurations on each engine, and ThunderAgent's official defaults and a variant that also charges each program the memory of its recurrent state.
The held-out runs of Figure~\ref{fig:app-robust}a keep the tie band, which changes one setting: Concur on stock vLLM at 23.6\,GiB runs a configuration that tied with its best one.
Appendix~\ref{app:27b} gives the settings on the 27B model, and Appendices~\ref{app:metrics-serving} and~\ref{app:compaction-systems} give the static caps of the compaction methods.

\subsection{Seeds and Aggregation}
\label{app:metrics-seeds}

Table~\ref{tab:app-aggregation} lists the seeds and the aggregation behind the reported results (\S\ref{sec:eval-setup}, Figure~\ref{fig:eval-main}).
Experiments use different sets of seeds, so the same configuration can show different values in different tables.

\begin{table*}[t]
\centering
\footnotesize
\caption{Number of seeds and aggregation behind the reported results.}
\label{tab:app-aggregation}
\begin{tabular}{@{}>{\raggedright\arraybackslash}p{2.7in}c>{\raggedright\arraybackslash}p{3.2in}@{}}
\toprule
Result & Seeds & Aggregation \\
\midrule
Figure~\ref{fig:eval-main}a and Table~\ref{tab:b40-main}, Qwen3.5-9B & 1 & The setting-selection seed \\
Figure~\ref{fig:eval-main}b and Table~\ref{tab:b40-main}, Qwen3.5-27B at 34.0\,GiB & per method & Mean over the seeds each method ran \\
Figure~\ref{fig:eval-main}b and Table~\ref{tab:b40-main}, Qwen3.5-27B at 20.0\,GiB & 1 & One seed \\
Table~\ref{tab:app-seeds}, \sys{} against Concur on our engine & 5 & Smallest to largest value over the seeds that both ran, the seed of Table~\ref{tab:b40-main} included; on the 9B model, the last row covers the four seeds that the stock-vLLM baselines ran \\
Figure~\ref{fig:app-robust}a & 3 & Mean over three held-out seeds, each baseline at its setting of Table~\ref{tab:b40-main} except one (Appendix~\ref{app:metrics-select}) \\
Figure~\ref{fig:eval-load} & 2 & Mean over two seeds other than that of Table~\ref{tab:b40-main} \\
Tables~\ref{tab:eval-memory-main} and~\ref{tab:app-memory} & 2 & Mean over the two seeds of Figure~\ref{fig:eval-load} at 0.40 sessions per second, over 300--1{,}200\,s (cold returns over 300--1{,}500\,s) \\
Figure~\ref{fig:eval-time} & 1 & One of the two seeds of Table~\ref{tab:app-memory} \\
Figures~\ref{fig:eval-main}c and~\ref{fig:app-bcp} & 2\,+\,2 & Mean over the two setting-selection seeds and, in Figure~\ref{fig:app-bcp}, over two held-out seeds; Figure~\ref{fig:eval-main}c shows the setting-selection runs \\
Figure~\ref{fig:app-robust}b & 1 & One seed \\
Tables~\ref{tab:motiv-compaction}, \ref{tab:b40-compaction} and~\ref{tab:eval-serving}; Figure~\ref{fig:motiv-compaction} & 2 & Mean over the two setting-selection seeds; the share of compactions that discarded a cache (Table~\ref{tab:motiv-compaction}) pools the two seeds \\
Figure~\ref{fig:app-capcurve} & 2 & Mean \\
Figure~\ref{fig:app-compaction} & 2\,+\,2 & Mean over the two setting-selection seeds and over two held-out seeds, with the settings selected on the former \\
Figure~\ref{fig:eval-quality} & -- & One continuation per fork and rule over 106 forks (Appendix~\ref{app:metrics-quality}) \\
Figure~\ref{fig:app-door-other} & 2 & Mean \\
Figure~\ref{fig:app-evict} & 6 & Mean change from LRU \\
\bottomrule
\end{tabular}
\end{table*}

\section{Motivation Experiments in Detail}
\label{app:motiv-compaction}

This appendix details two motivation experiments: harness compaction that does not consult the serving cache (\S\ref{sec:motiv-compaction}) and compaction without matching admission (\S\ref{sec:motiv-admission}).
All runs serve Qwen3.5-9B on our engine with the 10.9\,GiB pool.

\subsection{Harness Compaction and the Cache}
\label{app:metrics-motiv}

This subsection gives the settings and measures behind Table~\ref{tab:motiv-compaction} and Figure~\ref{fig:motiv-compaction} (\S\ref{sec:motiv-compaction}).

\begin{table*}[t]
\centering
\footnotesize
\caption{Compaction methods on both libraries: request throughput and, on long sessions, cohort completion and two cache measures.
No compaction and the harness methods run at their best static caps, while \sys{} uses its admission policy.
Qwen3.5-9B on our engine at 10.9\,GiB.}
\label{tab:motiv-compaction}
\setlength{\tabcolsep}{5pt}
\fitwidth{\begin{tabular}{@{}l c c c c c@{}}
\toprule
& Base library & \multicolumn{4}{c}{Long sessions} \\
\cmidrule(lr){2-2}\cmidrule(l){3-6}
Method & \shortstack{Requests\\per second} & \shortstack{Requests\\per second} & \shortstack{Completed\\(of 246)} & \shortstack{Compactions that discarded\\a cache still in the pool} & \shortstack{Prefill caused\\by compaction} \\
\midrule
No compaction & 4.74 & 4.34 & 154 & \multicolumn{2}{c}{no compactions} \\
Rolling observation masking & 2.96 (0.62$\times$) & 2.47 (0.57$\times$) & 39 & 93\% & 81\% \\
Tool-result clearing & 5.17 (1.09$\times$) & 5.42 (1.25$\times$) & 224 & 97\% & 16\% \\
Summarization & -- & 5.07 (1.17$\times$) & 203 & 99\% & 30\% \\
\midrule
\sys{} & 5.65 (1.19$\times$) & 6.58 (1.51$\times$) & 244 & 0\% & 0\% \\
\bottomrule
\end{tabular}}
\par\smallskip
\parbox{\linewidth}{\centering\scriptsize $\times$: relative to no compaction.}
\end{table*}

\paragraph{Settings.}
No compaction, rolling masking, clearing and summarization each run at the best static cap that the selection procedure (Appendix~\ref{app:metrics-select}) picks; Appendices~\ref{app:metrics-serving} and~\ref{app:compaction-systems} list the caps tested and selected.
Summarization never triggers on the base library, whose sessions end before their first summary, so Table~\ref{tab:motiv-compaction} has no base-library value for it.

\paragraph{Cache measures.}
The share of \emph{compactions that discarded a cache still in the pool} is measured on long sessions over whole runs.
For rolling masking, clearing and summarization, the measure is the share of rewrites that changed the prompt inside a cached prefix while the cache of the session's previous request was still in the pool, with a summary counted as one rewrite made when its call is sent.
For \sys{}, the measure is the share of compactions that the engine's check counts as giving up a token the pool still held, which is zero by construction (\S\ref{sec:design-ebc}).
\emph{Prefill caused by compaction} is the share of all prefilled tokens that a rewrite adds to a request whose previous cache is still in the pool, summary calls included.

\paragraph{Prompt length and re-prefill per cache loss.}
Figure~\ref{fig:motiv-compaction} adds two measures over the same runs.
\emph{Prompt tokens per request} is the mean prompt length of the agent requests that finish between 300\,s and 1{,}200\,s.
\emph{Tokens re-prefilled per cache loss} is the mean prompt length of those requests that lost their cache: cold returns whose cache the pool had evicted before they were scheduled, each of which re-prefilled its whole prompt.
Unlike the re-prefill per lost cache of Appendix~\ref{app:metrics-systems}, which counts only the tokens prefilled beyond a request's new tokens, this measure counts the whole prompt.
For summarization, the measure leaves out the request after a summary when the session's cache survived until the summary call was sent.
The light bars give both means for the prompts without compaction, 13.3K to 13.6K tokens per request and 13.8K to 15.5K per cache loss.

\paragraph{Reuse up to the first changed token.}
The log-based recount of \S\ref{sec:motiv-compaction} keeps each cache up to the first changed token, as on an attention-only model.
Rolling masking's rewrites would then still cause 69\% of its prefill, instead of the 81\% of Figure~\ref{fig:motiv-compaction}b.
We recounted the logged long-session requests of Table~\ref{tab:motiv-compaction} this way, with no memory charged for added states.

\subsection{Compaction and Existing Admission}
\label{app:motiv-admission}

This subsection gives the runs behind Figure~\ref{fig:motiv-both} (\S\ref{sec:motiv-admission}) and the ablation that separates context reduction from prompt switching.

\paragraph{Runs with and without compaction.}
In Figure~\ref{fig:motiv-both}, the bars without compaction come from the rows under \textit{Without compaction} in Table~\ref{tab:app-motiv-engine}: static caps and Concur.
The bars with compaction use the plans of \sys{}'s GPU replays.
Under Concur, the engine applies these plans about 420 times a run, nearly all where the cache survived (\S\ref{sec:design-ebc}).
Concur admits 21.4 sessions on average against 22.2 without compaction and serves 4.50 requests per second against 4.61.
With these plans, static caps of 36, 40, 44 and 48 serve 5.77, 5.75, 5.76 and 5.42 requests per second.
None of these caps is all-cold, though at a cap of 48 a third of the returning requests are cold.

\begin{table}[htb]
\centering
\footnotesize
\caption{Static caps and Concur without compaction and with prefix-preserving compaction under an earlier masking policy, and a static cap of 36 with that policy's padded ablation (Qwen3.5-9B, our engine, 10.9\,GiB, base library).
$^{\dagger}$\,All-cold on every seed.}
\label{tab:app-motiv-engine}
\setlength{\tabcolsep}{3pt}
\fitwidth{\begin{tabular}{@{}l r r r r r@{}}
\toprule
Configuration & \shortstack{Live\\sessions} & Compactions & \shortstack{Cold\\returns}
 & \shortstack{Requests\\per second} & \shortstack{Completed\\(of 246)} \\
\midrule
\multicolumn{6}{@{}l}{\textit{Without compaction}} \\
\quad Static cap 24 (the best) & 24.0 & 0 & 0.2\% & 4.74 & 246 \\
\quad Concur & 22.2 & 0 & 0.1\% & 4.61 & 246 \\
\quad Static cap 36 & 36.0 & 0 & 95.5\% & 1.81$^{\dagger}$ & 161 \\
\addlinespace[2pt]
\multicolumn{6}{@{}l}{\textit{Padded ablation (same condition, masked results padded back)}} \\
\quad Static cap 36 & 36.0 & 447 & 94.6\% & 1.82$^{\dagger}$ & 161 \\
\addlinespace[2pt]
\multicolumn{6}{@{}l}{\textit{Earlier masking policy}} \\
\quad Static cap 36 & 35.9 & 271 & 6.8\% & 5.79 & 246 \\
\quad Static cap 40 & 39.1 & 355 & 10.5\% & 5.79 & 246 \\
\quad Static cap 44 & 43.0 & 495 & 17.8\% & 5.70 & 246 \\
\quad Static cap 48 & 47.2 & 701 & 62.6\% & 4.07$^{\dagger}$ & 246 \\
\quad Concur & 20.9 & 1 & 0.0\% & 4.45 & 246 \\
\bottomrule
\end{tabular}}
\end{table}

\paragraph{Earlier masking policy and padded ablation.}
The other rows of Table~\ref{tab:app-motiv-engine} are separate runs of prefix-preserving compaction with an earlier masking policy and of its padded ablation (\S\ref{sec:motiv-admission}).
The earlier policy masks each older tool call with its result, at most twice per session and only when masking removes at least 2{,}048 tokens.
The padded ablation switches under the same condition but pads the masked results back to full length.
At a cap of 36, compaction keeps the server out of all-cold episodes and the padded ablation does not (5.79 against 1.82 requests per second).
At a cap of 48, the server goes all-cold under the earlier policy, at 4.07 requests per second.
Table~\ref{tab:app-motiv-engine} counts cold returns from 300 to 1{,}500\,s, with compacted requests counted as cold.

\section{Serving Throughput in Detail}
\label{app:e2e}

This appendix gives the full results behind \S\ref{sec:eval-e2e} and \S\ref{sec:eval-load}, and the concurrency and cache-use comparison behind \S\ref{sec:eval-where}.

\begin{table*}[t]
\centering
\small
\caption{Request throughput (requests per second) of every configuration in Figure~\ref{fig:eval-main}a and~b, with cohort completion out of 246 in parentheses.
Baselines with an admission setting run at their best tested one; \sys{}'s admission has no cap or threshold to tune.
Bold marks the highest request throughput in each column, and $^{\dagger}$ marks all-cold runs.}
\label{tab:b40-main}
\setlength{\tabcolsep}{7pt}
\begin{tabular}{@{}lccccc@{}}
\toprule
 & \multicolumn{3}{c}{Qwen3.5-9B} & \multicolumn{2}{c}{Qwen3.5-27B} \\
\cmidrule(lr){2-4}\cmidrule(l){5-6}
Method & 10.9\,GiB & 15.7\,GiB & 23.6\,GiB & 20.0\,GiB & 34.0\,GiB \\
\midrule
\multicolumn{6}{@{}l}{\textit{Our engine}} \\
\quad \sys{} & \textbf{5.82 (246)} & \textbf{6.04 (246)} & \textbf{6.14 (246)} & \textbf{1.80 (129)} & \textbf{2.03 (149)} \\
\quad Concur (no compaction) & 4.80 (246) & 5.32 (246) & 6.02 (246) & 1.36 (71) & 1.74 (118) \\
\midrule
\multicolumn{6}{@{}l}{\textit{Stock vLLM}} \\
\quad Static cap & 3.08 (246) & 3.55 (246) & 4.68 (246) & 1.08 (6) & 1.43 (72) \\
\quad Concur & 3.25 (246) & 4.13 (246) & 5.07 (246) & 1.08 (18) & 1.37 (72) \\
\quad ThunderAgent & 2.93$^{\dagger}$ (132) & 2.94$^{\dagger}$ (129) & 2.82$^{\dagger}$ (134) & 1.34$^{\dagger}$ (25) & 1.27$^{\dagger}$ (26) \\
\quad Continuum (TTL pin) & 1.69$^{\dagger}$ (126) & 1.78$^{\dagger}$ (133) & 1.93$^{\dagger}$ (159) & 0.54$^{\dagger}$ (0) & 0.57$^{\dagger}$ (0) \\
\quad Agentix-style PLAS priority & 3.11$^{\dagger}$ (70) & 3.11$^{\dagger}$ (71) & 3.38$^{\dagger}$ (106) & 1.31$^{\dagger}$ (14) & 1.31$^{\dagger}$ (14) \\
\quad No admission control & 2.53$^{\dagger}$ (52) & 2.54$^{\dagger}$ (56) & 2.48$^{\dagger}$ (61) & 1.05$^{\dagger}$ (9) & 1.05$^{\dagger}$ (9) \\
\bottomrule
\end{tabular}
\end{table*}

\paragraph{Settings and baselines.}
Appendix~\ref{app:metrics-select} gives the selection procedure and the candidate settings of the baselines, and Appendix~\ref{app:27b} adds the settings of the Qwen3.5-27B columns.
In each column, the strongest baseline is Concur on our engine.
The \emph{best stock-vLLM baseline} is the stock-vLLM row with the highest request throughput, all-cold rows included.
At 20.0\,GiB, the best stock-vLLM baseline is the all-cold ThunderAgent, at 1.34 requests per second against 1.08 for the best stock-vLLM row that is not all-cold.

\subsection{Paired and Held-Out Seeds}
\label{app:heldout}

\begin{table*}[t]
\centering
\small
\caption{\sys{} against Concur on our engine over five paired seeds: request throughput (requests per second) from the smallest to the largest value over the seeds, and their ratio.}
\label{tab:app-seeds}
\setlength{\tabcolsep}{5pt}
\begin{tabular}{@{}l ccc cc@{}}
\toprule
 & \multicolumn{3}{c}{Qwen3.5-9B} & \multicolumn{2}{c}{Qwen3.5-27B} \\
\cmidrule(lr){2-4}\cmidrule(l){5-6}
 & 10.9\,GiB & 15.7\,GiB & 23.6\,GiB & 20.0\,GiB & 34.0\,GiB \\
\midrule
\sys{} & 5.56--5.90 & 6.00--6.17 & 6.14--6.27 & 1.63--1.88 & 2.01--2.06 \\
Concur on our engine & 4.30--4.80 & 4.97--5.51 & 5.93--6.07 & 1.24--1.45 & 1.58--1.81 \\
Ratio on each seed & 1.19--1.32 & 1.09--1.24 & 1.02--1.04 & 1.30--1.37 & 1.11--1.30 \\
Ratio of the means & 1.24 & 1.14 & 1.03 & 1.32 & 1.17 \\
\sys{} over the best stock-vLLM baseline & 1.76--1.89 & 1.43--1.50 & 1.21--1.33 & 1.26--1.38 & 1.40--1.43 \\
\bottomrule
\end{tabular}
\end{table*}

\paragraph{Five paired seeds.}
\sys{} serves more requests per second than Concur on our engine on every seed and at every pool (Table~\ref{tab:app-seeds}).
The margin varies mostly through Concur, whose window settles at 20 to 24 sessions at 10.9\,GiB and at 24 to 32 at 15.7\,GiB, while \sys{}'s request throughput on the 9B model moves by at most 6\%.

\begin{figure*}[t]
\centering
\includegraphics[width=\textwidth]{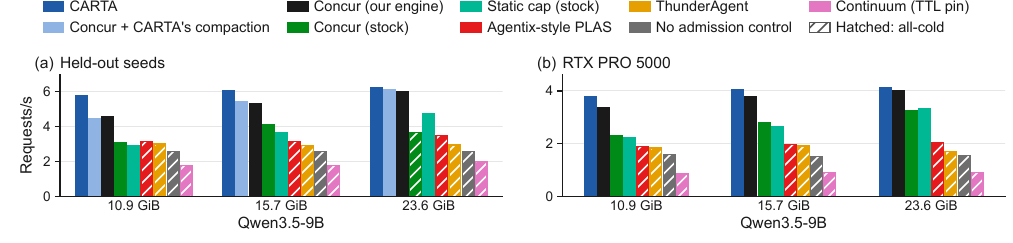}
\caption{\sys{} serves the most requests per second on held-out seeds and on a second GPU.
Qwen3.5-9B; hatched bars are all-cold.
(a) RTX PRO 6000, held-out seeds, with the baselines at the settings of Appendix~\ref{app:metrics-select}; Concur with \sys{}'s compaction uses the earlier masking policy of Appendix~\ref{app:motiv-admission}, and Concur (stock) at 23.6\,GiB is all-cold on two of the three seeds.
(b) One RTX PRO 5000.}
\label{fig:app-robust}
\end{figure*}

\paragraph{Held-out seeds.}
On held-out seeds, \sys{} completes every scored session at every pool (Figure~\ref{fig:app-robust}a).
\sys{} serves 1.27$\times$ the strongest baseline at 10.9\,GiB, Concur on our engine, and 1.11$\times$ the strongest baseline at 15.7\,GiB, Concur on our engine with \sys{}'s compaction under the earlier masking policy.
At 23.6\,GiB, \sys{} serves 1.03$\times$ Concur on our engine, and Concur with the earlier masking policy ties \sys{} (1.02$\times$).

\subsection{Completion Time, Load and Cache Use}
\label{app:load}

\paragraph{Completion time.}
In the 10.9\,GiB runs of Table~\ref{tab:b40-main}, \sys{} has finished all 485 sessions 1{,}647\,s after the first arrival, and Concur on our engine after 1{,}945\,s.
The static cap and Concur on stock vLLM have finished 438 and 443 of the 485 when the run ends at 2{,}400\,s.
In the 15.7 and 23.6\,GiB runs, \sys{} finishes all sessions after 1{,}589 and 1{,}541\,s and Concur on our engine after 1{,}748 and 1{,}578\,s, while every other method finishes later or not within the run.
\sys{} also finishes before Concur on our engine on each seed of Figure~\ref{fig:app-robust}a.

\paragraph{Arrival-rate sweep.}
The sweep of Figure~\ref{fig:eval-load} uses the base library at 10.9\,GiB, with each method at its setting of Table~\ref{tab:b40-main}.
Even at 0.20 sessions per second, the sessions offer 3.5 requests per second, more than the 3.1 that the static cap on stock vLLM serves.
ThunderAgent, Continuum, PLAS and uncontrolled vLLM go all-cold even at this arrival rate.

\begin{table*}[t]
\centering
\small
\caption{Concurrency and cache use of every method, the full version of Table~\ref{tab:eval-memory-main}: Qwen3.5-9B at 10.9\,GiB and 0.40 sessions per second.
Running and Waiting count the requests running in the engine and waiting in the engine queue.
$^{\dagger}$ marks all-cold values.}
\label{tab:app-memory}
\setlength{\tabcolsep}{6pt}
\begin{tabular}{@{}l rrrrrr@{}}
\toprule
Method & Live & Running & Waiting & Running memory & Cold returns & Req./s \\
\midrule
\sys{} & 34.6 & 27.3 & 0.1 & 88\% & 5.7\% & 5.78 \\
Concur, our engine & 20.9 & 15.1 & 0.0 & 56\% & 0.0\% & 4.51 \\
Static cap, stock vLLM & 16.0 & 11.8 & 0.3 & 41\% & 12.6\% & 3.04 \\
Concur, stock vLLM & 17.1 & 11.8 & 0.2 & 39\% & 14.8\% & 3.14 \\
ThunderAgent & 220.1 & 42.2 & 13.1 & 90\% & 99.5\% & 3.04$^{\dagger}$ \\
Continuum (TTL pin) & 231.5 & 25.5 & 202.7 & 90\% & 100\% & 1.75$^{\dagger}$ \\
Agentix-style PLAS priority & 264.6 & 39.3 & 219.2 & 78\% & 100\% & 3.14$^{\dagger}$ \\
No admission control & 255.2 & 37.3 & 212.9 & 89\% & 99.3\% & 2.57$^{\dagger}$ \\
\bottomrule
\end{tabular}
\end{table*}

\paragraph{Concurrency and cache use.}
In Table~\ref{tab:app-memory}, the four all-cold configurations admit 220 to 265 sessions on average, and nearly every returning request is cold.

\begin{figure*}[t]
\centering
\includegraphics[width=\textwidth]{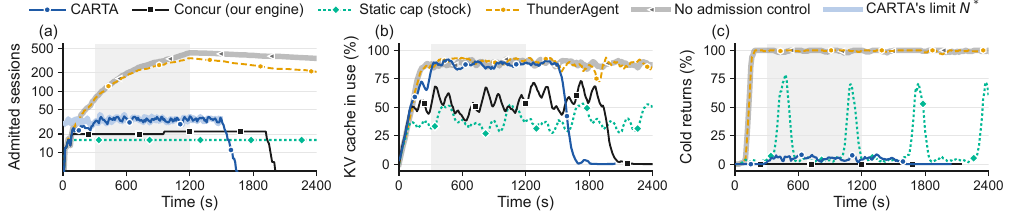}
\caption{Representative time traces on Qwen3.5-9B at 10.9 GiB and 0.40 arrivals per second.
(a) Live sessions and \sys{}'s computed admission limit $N^{*}$.
(b) Memory held by running requests as a share of the cache pool.
(c) Share of returning requests that are cold.
Panels (b) and (c) use 60-second windows.
Arrivals stop at 1,200 s, and shading marks the 300--1,200 s throughput measurement window.}
\label{fig:eval-time}
\end{figure*}

\paragraph{Admission and cache use over time.}
In the traces of Figure~\ref{fig:eval-time}, \sys{} tracks its computed admission limit and maintains more live sessions than Concur on the same engine, while relatively few returning requests are cold.
The stock static cap experiences recurring bursts of cache loss.
ThunderAgent and vLLM without admission control admit many more sessions, and nearly every returning request is cold despite high memory occupancy by running requests.

\subsection{Larger Model: Qwen3.5-27B}
\label{app:27b}

This subsection gives the settings and additional measurements behind the Qwen3.5-27B columns of Table~\ref{tab:b40-main} (\S\ref{sec:eval-e2e}).

\paragraph{Settings.}
A static cap needs tuning on this model as well: on one seed at 34.0\,GiB, static caps of 12, 16, 20 and 24 sessions on stock vLLM serve 1.23, 1.42, 1.07 and 0.61 requests per second, and the cap of 24 drives the server all-cold.
The selection procedure (Appendix~\ref{app:metrics-select}) chose the cap of 16, and ThunderAgent ran at its official defaults.
At 20.0\,GiB, the selection procedure chose a static cap of 12 from caps of 8, 12 and 16, which serve 0.91, 1.08 and 0.61 requests per second; the cap of 16 drives the server all-cold.

\paragraph{Cohort completion.}
No method finishes the scored cohort on this model, so cohort completion depends on the length of the run.
Counting every session that finishes within the run, \sys{} finishes 246 at 20.0\,GiB, against 188 for Concur on our engine and 123 for the stock static cap.
At 34.0\,GiB, \sys{} finishes 269, against 238 and 191.

\paragraph{Half the arrival rate.}
On one seed at 34.0\,GiB, \sys{} serves 1.24$\times$ Concur on our engine at 0.20 sessions per second, against 1.12$\times$ at 0.40.

\paragraph{The 20.0\,GiB pool.}
With the 20.0\,GiB pool, \sys{} serves 1.32$\times$ Concur on our engine, against 1.12$\times$ on the same seed at 34.0\,GiB.
The difference comes from Concur's controller, which admits 20 sessions until about 800\,s and then cuts its window to about 10 sessions by 930\,s.
Concur thus serves 1.65 requests per second in the first third of the measurement window and 1.02 in the last, against 1.84 and 1.79 for \sys{}.
At 34.0\,GiB, Concur cuts its window in the same way on one of the five paired seeds, the one with the largest ratio (1.30), and \sys{} serves more than Concur on our engine in each third of every run.

The four all-cold configurations (ThunderAgent, Continuum, PLAS and uncontrolled vLLM) re-prefill nearly every returning request at both pools, so they serve from 5\% less (Continuum) to 5\% more (ThunderAgent) at 20.0\,GiB than at 34.0\,GiB.

\subsection{Different Hardware}
\label{app:second-gpu}

We repeat the 9B comparison on one NVIDIA RTX PRO 5000 Blackwell (\S\ref{sec:eval-e2e}).

\sys{} completes all 246 scored sessions at every pool and serves 1.63$\times$, 1.45$\times$ and 1.24$\times$ the best stock-vLLM baseline at 10.9, 15.7 and 23.6\,GiB, and 1.12$\times$, 1.07$\times$ and 1.03$\times$ Concur on our engine (Figure~\ref{fig:app-robust}b).
A second run of Concur's chosen setting on this GPU changed its request throughput by up to 13.8\%, against 2.1\% on the RTX PRO 6000 (Appendix~\ref{app:metrics-select}).

\subsection{Different Workload: BrowseComp-Plus}
\label{app:bcp}

We repeat the 9B comparison at 10.9\,GiB on a second workload, BrowseComp-Plus search-agent sessions (\S\ref{sec:eval-e2e}).

\paragraph{Workload.}
BrowseComp-Plus~\citep{browsecompplus} fixes the corpus that deep-research agents search to answer its 830 questions.
The benchmark's released runs of GPT-5 and o3 with BM25 search supply 119 sessions on distinct questions.
Each search returns five document snippets, so each tool result adds about 3.0K tokens, and a session averages 11.6 requests.
A session covers roughly the first 12 searches of a released run, as under a context limit.
Each request decodes the visible output recorded in the released run, about 50 tokens, an engine step prefills at most 2{,}048 tokens, and sessions arrive at 0.60 per second.

\begin{figure*}[t]
\centering
\includegraphics[width=\textwidth]{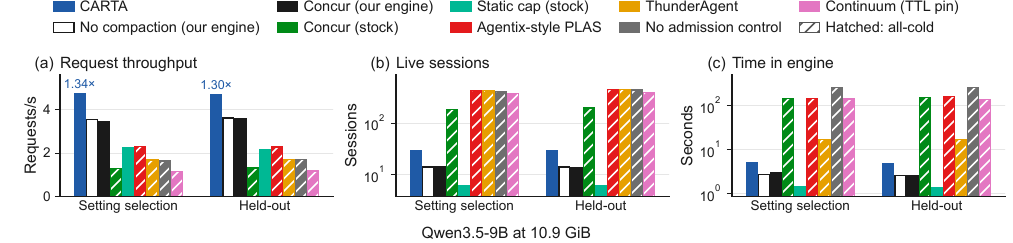}
\caption{On BrowseComp-Plus, \sys{} serves 1.34$\times$ and 1.30$\times$ the request throughput of no compaction on the setting-selection and held-out seeds and keeps about twice as many sessions live.
Qwen3.5-9B at 10.9\,GiB; hatched bars are all-cold.
(a) Request throughput; the numbers give \sys{}'s ratio to no compaction.
(b) Mean live-session count (log scale).
(c) Mean time a request spends in the engine (log scale).}
\label{fig:app-bcp}
\end{figure*}

\paragraph{Results.}
\sys{} has the highest request throughput on both the setting-selection runs (Figure~\ref{fig:eval-main}c) and the held-out runs, 1.34$\times$ and 1.30$\times$ that of no compaction (Figure~\ref{fig:app-bcp}a).
Every row on our engine completes all 246 sessions.
Per seed, \sys{} serves 1.30--1.36$\times$ no compaction and 1.30--1.45$\times$ Concur on our engine.
\sys{} admits 29.4 sessions on average, against 14 at the best static cap without compaction, and loses more caches, 19.5 against 1.3 per 100 requests.
A lost cache, however, costs \sys{} 0.92K tokens of re-prefill, against 22.0K without compaction, whose sessions come back with their whole history.
\sys{}'s requests spend longer in the engine, 5.0\,s against 2.7\,s on the setting-selection runs.

\paragraph{A larger pool without compaction.}
On the held-out seeds, \sys{} at 10.9\,GiB serves 1.13$\times$ the request throughput of the same model without compaction at 48.3\,GiB, 4.4 times the memory.
The 48.3\,GiB server runs at a static cap of 30, holds 30 sessions throughout, loses no cache, and serves 1.15$\times$ no compaction at 10.9\,GiB.

\paragraph{Stock vLLM.}
Five of the six stock-vLLM rows are all-cold.
On the setting-selection runs, the best of the six is the all-cold PLAS, which completes 2 of the 246 sessions; \sys{} serves 2.07$\times$ the request throughput of PLAS and 2.09$\times$ that of the static cap, the best row that is not all-cold.
Concur serves 2.67$\times$ as many requests per second on our engine as on stock vLLM.

\section{Admission and Eviction in Detail}
\label{app:admission}

This appendix details \sys{}'s admission and eviction in the replays (\S\ref{sec:eval-where}).

\subsection{The Admission Limit in the Replays}
\label{app:limit}

\sys{} admits the next session only when $N+1\leq\lfloor N^{*}\rfloor$, where $N$ is the live-session count and $N^{*}$ the admission limit of Eq.~\eqref{eq:door}, and does not revoke admissions when the limit falls (\S\ref{sec:design-door}).

\paragraph{How closely $N$ follows the limit.}
In the runs of Table~\ref{tab:b40-main}, $N$ is above $\lfloor N^{*}\rfloor$ in 56\%, 42\% and 32\% of the seconds between 300\,s and 1{,}200\,s at the three 9B pools.
On the 27B model at 34.0\,GiB, $N$ is above the limit in 66--68\% of these seconds.
The excess is at most seven sessions, and at most ten on long sessions.
Averaged over these seconds, $N$ is about one session above the limit in force at 10.9\,GiB and on the 27B model.
Under \sys{}, the engine preempts 0.5 requests per 100 on the 9B model at 10.9\,GiB and 1.3 per 100 on the 27B model at 34.0\,GiB.

\paragraph{Why the limit exceeds the uncompacted capacity.}
The limit admits more sessions than fit without compaction for two reasons.
First, sessions compacted earlier are smaller, which lowers $\bar r_{\mathrm{act}}$ and the idle sessions' footprints.
Second, an idle session not yet compacted also counts at the mean planned compacted footprint $\bar v_F$ instead of its current footprint.
The first effect is the larger: recomputed from the logs of two long-session runs at 10.9\,GiB with each idle session at its current footprint, the limit is 1.7 sessions lower, out of 32.

\paragraph{Admission across pools.}
The mean live-session counts of \S\ref{sec:eval-where} come from the runs of Table~\ref{tab:b40-main}.
Over these runs and those of Figure~\ref{fig:app-robust}a, \sys{}'s admission limit admits 35.2, 46.9 and 62.5 sessions on average at 10.9, 15.7 and 23.6\,GiB.
At 15.7 and 23.6\,GiB, \sys{}'s admission queue is empty part of the time (\S\ref{sec:eval-where}), and so is the queue of Concur on our engine at 23.6\,GiB.

\subsection{Admission With Existing Compaction}
\label{app:door-other}

To test whether the admission policy depends on the compaction it is paired with (\S\ref{sec:design-door}, \S\ref{sec:eval-where}), we run no compaction, rolling masking, clearing, summarization and SinkWin under \sys{}'s admission limit.
The runs use the RTX PRO 5000 with long sessions at 10.9\,GiB.

\paragraph{Footprint accounting.}
Every method runs under Eq.~\eqref{eq:door} with its own footprints.
An idle session counts at the footprint that the method's rule leaves it with at its next request.
This footprint is the session's full footprint unless rolling masking or clearing rewrites the prompt, or a summary is due, at that request; for SinkWin, it is the cache units that the engine keeps.
A request in the engine counts at its full footprint, capped for SinkWin at the engine's bound on a request's cache.

\begin{figure}[htb]
\centering
\includegraphics[width=\linewidth]{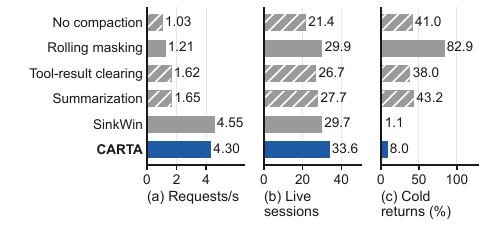}
\caption{With every method under \sys{}'s admission limit, \sys{}'s compaction keeps the most sessions live, and only \sys{} and SinkWin keep cold returns low.
Compaction methods on one RTX PRO 5000: Qwen3.5-9B on long sessions at 10.9\,GiB; hatched bars are all-cold.
(a) Request throughput.
(b) Mean live-session count.
(c) Share of returning requests that are cold.}
\label{fig:app-door-other}
\end{figure}

\paragraph{Results.}
Under \sys{}'s admission limit, no compaction, clearing and summarization enter all-cold episodes, and 38--43\% of their returning requests are cold over the whole window (Figure~\ref{fig:app-door-other}).
\sys{} has the highest live-session count, 33.6, with 8\% of returning requests cold.
SinkWin also avoids the loss loop: few of its caches are lost, and it serves 4.55 requests per second against \sys{}'s 4.30.
Rolling masking carries no all-cold mark because the mark counts only caches lost in the pool (Appendix~\ref{app:metrics-systems}), yet 82.9\% of its returning requests are cold and it serves 1.21 requests per second.

\subsection{Compaction-Aware Eviction}
\label{app:evict}

\paragraph{Method.}
We compare \sys{}, which evicts in the order of Eq.~\eqref{eq:evict}, with \emph{LRU}, the same system evicting in the substrate's least-recently-used order (\S\ref{sec:design-overview}).
Both run in a timing model of the Qwen3.5-9B engine.
In this model, an engine step takes a fixed time plus a time per scheduled request and a time per prefilled token, all three fitted to our 9B replays.
At 10.9\,GiB, the timing model's request throughput under LRU comes within 1.4\% of that of our GPU replays in five comparisons, on both libraries and at 0.40 and 0.60 sessions per second.

\paragraph{Inputs of the order.}
The residual tool time $R$ is computed from all of the replay's tool times, and the remaining-request estimate $\bar L_j$ from all of the library's sessions.
The session's end sets the horizon $T$ (\S\ref{sec:design-evict}) for 90--100\% of the caches that \sys{} ranks on the base library, and the next loss sets the horizon for 38--74\% on long sessions.

\begin{figure*}[t]
\centering
\includegraphics[width=\textwidth]{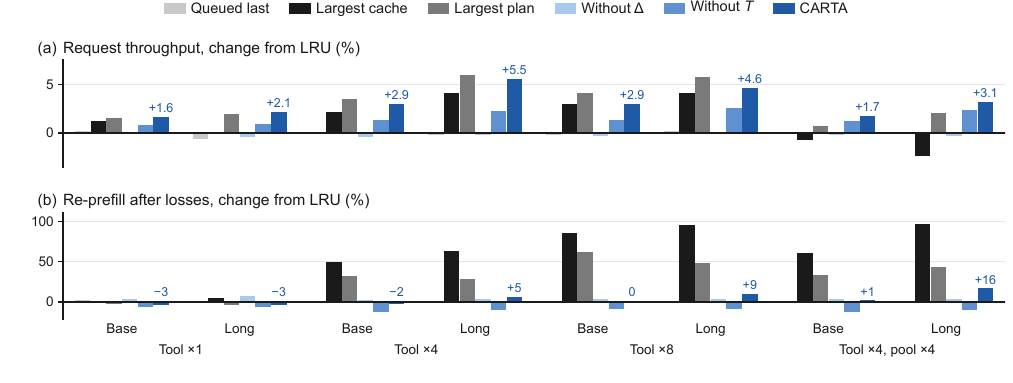}
\caption{\sys{}'s eviction order serves more requests per second than LRU in every scenario.
Eviction orders under \sys{}'s admission limit on Qwen3.5-9B, mean change from LRU; the numbers give \sys{}'s values.
Tool time and pool are multiples of the replay's tool times and of 10.9\,GiB, Base and Long are the base library and long sessions, and Largest cache evicts the largest idle cache.
(a) Request throughput.
(b) Re-prefill after losses.}
\label{fig:app-evict}
\end{figure*}

\paragraph{Scenarios.}
At 10.9\,GiB, most tool calls end within a second, so an eviction under LRU chooses among only 2.4 idle caches on average on the base library and 2.8 on long sessions.
More caches compete when tool calls last longer.
We therefore also make every nonzero tool time four and eight times as long, and evaluate a pool four times as large with tool times four times as long.
Sessions arrive at 0.40 per second per 10.9\,GiB of pool.
These scenarios run in scaled time: instead of lengthening the recorded tool times, the timing model makes every engine step four or eight times as fast.
The admission limit, updated once per scaled second, then lets $N$ rise by at most one session per four or eight seconds.

\paragraph{Results.}
\sys{} achieves higher request throughput than LRU in every configuration and on every seed, by 1.6--5.5\% on average (Figure~\ref{fig:app-evict}a).
\sys{}'s losses fall on sessions whose plans mask more of their context.
A lost cache costs 2--17\% less re-prefill when its session returns, each running request holds 4--16\% less memory, and the admission limit admits 1.0--13.9 more sessions on average.
Where many caches compete, \sys{} loses more of them, 22--43\% more per request on long sessions, so the GPU time spent re-prefilling lost caches changes by $-$2 to +16\%.

\paragraph{Ablations.}
The gain comes from what the plans mask.
Evicting the caches of queued sessions last (\emph{Queued last}) changes little on its own, and without $\Delta$, \sys{} gains nothing over LRU.
Without $T$, \sys{} re-prefills 6--12\% less than LRU but serves 0.5--3.3 percentage points less than with $T$, on every seed.

\paragraph{Single-quantity orders.}
Orders that rank caches by a single quantity trade losses for admission.
With tool calls four or eight times as long, evicting the cache whose plan masks the most (\emph{Largest plan}) serves 0.4--1.2 points more than \sys{}, because more of its losses compact sessions deeply and the admission limit admits more sessions.
In these scenarios, Largest plan re-prefills 28--62\% more than LRU, against $-$2 to +9\% for \sys{}.
With the larger pool, Largest plan serves 1.0--1.1 points less than \sys{}, on every seed.

\section{Serving Cost of Compaction Methods}
\label{app:compaction}

This appendix gives the GPU-replay measurements behind the serving-cost comparison of \S\ref{sec:eval-compaction} and the static-cap curves of \S\ref{sec:eval-where}.
Unless noted, the compared methods run on our engine with Qwen3.5-9B and a 10.9\,GiB cache pool.
Appendix~\ref{app:setup} gives the configuration of each method.

\subsection{Serving Cost on Long Sessions}
\label{app:metrics-serving}

Table~\ref{tab:eval-serving} compares the serving cost of five methods on long sessions (\S\ref{sec:eval-compaction}).

\begin{table}[htb]
\centering
\footnotesize
\caption{Serving cost on long sessions at 10.9\,GiB, with Qwen3.5-9B on our engine.
Bold marks the highest request throughput.}
\label{tab:eval-serving}
\setlength{\tabcolsep}{2pt}
\fitwidth{\begin{tabular}{@{}l ccccc@{}}
\toprule
 & \shortstack{No\\compaction} & \shortstack{Tool-result\\clearing} & \shortstack{Summari-\\zation} & SinkWin & \sys{} \\
\midrule
Requests per second & 4.34 & 5.42 & 5.07 & \textbf{6.96} & 6.58 \\
Live sessions & 16 & 24 & 24 & 28 & 32.7 \\
Running memory & 50\% & 67\% & 63\% & 61\% & 85\% \\
History removed & 0\% & 21\% & 30\% & (40\%) & 34\% \\
Lost caches per 100 req. & 0.0 & 1.9 & 1.5 & 0.0 & 6.3 \\
Re-prefill per lost cache & -- & 11.4K & 10.5K & -- & 4.7K \\
Prefill per request & 0.77K & 1.17K & 1.32K & 0.77K & 1.05K \\
Session time waiting & 0\% & 0\% & 5.8\% & 0\% & 0\% \\
\bottomrule
\end{tabular}}
\end{table}

\paragraph{Settings.}
The no-compaction, clearing and \sys{} columns are the long-session runs of Table~\ref{tab:b40-compaction}.
Summarization and SinkWin run at static caps of 24 and 28, which the selection procedure (Appendix~\ref{app:metrics-select}) picks from \{16, 20, 24, 28, 32\} and \{20, 24, 28, 32, 36\}.

\paragraph{Measures.}
Appendix~\ref{app:metrics-systems} defines live sessions, running-request memory and prefill per request.
For a run held at its static cap, the live-session count in Table~\ref{tab:eval-serving} is the cap.
Running-request memory includes summarization's summary calls, which account for 5--6\% of the pool.
\emph{History removed} is one minus the ratio of the tokens in the prompts sent to the tokens that the same requests would send without compaction, over the agent requests that finish between 300\,s and 1{,}200\,s.
SinkWin sends the whole history, so its value in parentheses is the share of the history outside the 18 cache units that SinkWin keeps, which the attention layers no longer see.

Prefill per request also includes summarization's summary calls.
\emph{Session time waiting} is the share of the sessions' time spent waiting for their own summary calls, from sending a summary call to sending the agent request that follows as soon as the call returns.
A summary call stalls its session for 11.3\,s on average and up to 117\,s.

\paragraph{Rolling masking and the reference rule.}
Rolling masking at its static cap of 28 (Table~\ref{tab:b40-compaction}) prefills 6.98K tokens per request, removes 41\% of the history and re-prefills 7.9K tokens per lost cache.
The reference rule, run under \sys{}'s admission limit, prefills 1.30K tokens per request, removes 18\% of the history and re-prefills 8.9K tokens per lost cache.

\paragraph{Lost caches and hit rate.}
No compaction loses 2 caches in its two runs and SinkWin none, too few to compute a re-prefill per lost cache.
The prefix-cache hit rate, the share of the agent requests' prompt tokens found in the cache, is 94\% without compaction and for SinkWin, 89\% for clearing and summarization (86\% for summarization when its summary calls are counted) and 88\% for \sys{}.

\paragraph{Switches.}
In its long-session runs, \sys{} switches 13 to 14 times per 100 requests.
Of these switches, 54\% find the cache whole up to the first masked token, the surviving-prefix case of \S\ref{sec:design-ebc}.
The switches that find the cache whole prefill 0.76K tokens, the tail that a returning request with its cache intact also prefills.
Another 41\% find the cache already lost on arrival.
A further 5\% lose the cache after arrival, including 1.4\% of all switches that lose it after more than one prefix lookup.
Every returning request whose cache was evicted was switched, so 12\% of the lost caches were lost after arrival.
The base library gives a similar share (13\%), against 37\% on the 27B model at 34.0\,GiB.
For prefix-preserving compaction under a static cap, the share of caches lost after arrival rises with the cap on the base library, from 7\% at 32 sessions to 44\% at 48.

\paragraph{Why summarization serves less.}
\sys{} serves 1.30$\times$ the request throughput of summarization because it admits 32.7 sessions against 24, the most of the five methods (Table~\ref{tab:eval-serving}), while each of its sessions sends 0.95$\times$ as many requests per second.
By Little's law~\citep{little1961}, request throughput equals the live-session count divided by the time a session takes per request.
The time per request is 4.97\,s under \sys{}, with 3.64\,s in the engine and 1.33\,s for the tool call.
Under summarization, the time per request is 4.74\,s, with 3.12\,s in the engine, 1.34\,s for the tool call and 0.27\,s waiting for a summary call.

The prefill of the summary calls does not explain the throughput gap.
A variant whose summary call reuses the session's cached prompt prefills 1.10K tokens per request, about as many as \sys{}, yet at a cap of 24 it serves 5.24 requests per second, 3\% more than summarization and 20\% less than \sys{}.

\subsection{Static Caps and Held-Out Seeds}
\label{app:compaction-systems}

\begin{figure}[t]
\centering
\includegraphics[width=\linewidth]{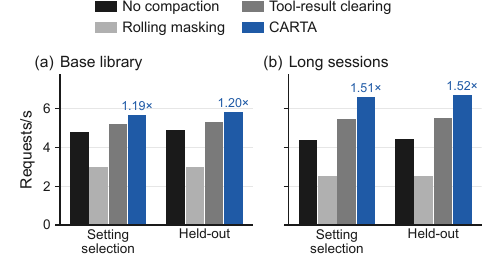}
\caption{\sys{} serves the most requests per second of the four methods on both libraries and both sets of seeds.
Qwen3.5-9B at 10.9\,GiB, with each baseline at its best static cap; the held-out base-library runs use 0.60 sessions per second instead of 0.40.
The numbers give \sys{}'s request throughput relative to no compaction.
(a) Base library.
(b) Long sessions.}
\label{fig:app-compaction}
\end{figure}

\begin{table*}[t]
\centering
\footnotesize
\caption{The setting-selection runs of Figure~\ref{fig:app-compaction} in detail: Qwen3.5-9B at 10.9\,GiB.}
\label{tab:b40-compaction}
\setlength{\tabcolsep}{3.5pt}
\fitwidth{\begin{tabular}{@{}l cccc cccc@{}}
\toprule
 & \multicolumn{4}{c}{Base library} & \multicolumn{4}{c}{Long sessions} \\
\cmidrule(lr){2-5}\cmidrule(l){6-9}
Method & \shortstack{Session\\time (s)} & \shortstack{Cache per\\session (GiB)} & \shortstack{Cold (\%)\\lost / self} & \shortstack{Prefill per\\request (K)} & \shortstack{Session\\time (s)} & \shortstack{Cache per\\session (GiB)} & \shortstack{Cold (\%)\\lost / self} & \shortstack{Prefill per\\request (K)} \\
\midrule
No compaction & 86 & 0.29 & 0.2 / 0.0 & 1.03 & 144 & 0.34 & 0.0 / 0.0 & 0.77 \\
Rolling masking & 161 & 0.29 & 5.1 / 44.1 & 4.80 & 443 & 0.29 & 7.4 / 70.7 & 6.98 \\
Tool-result clearing & 92 & 0.27 & 1.5 / 1.3 & 1.20 & 173 & 0.31 & 2.0 / 1.8 & 1.17 \\
\sys{} & 105 & 0.27 & 5.6 / 0.0 & 1.19 & 194 & 0.28 & 6.5 / 0.0 & 1.05 \\
\bottomrule
\end{tabular}
}
\end{table*}

\paragraph{Settings.}
No compaction, rolling masking and clearing each run, per library, at the static cap that the selection procedure (Appendix~\ref{app:metrics-select}) picks.
For no compaction, the caps tested (base library / long sessions) are \{20, 24, 28, 32, 36, 40\} / \{12, 16, 20, 24, 28\}, with 24 / 16 selected.
For rolling masking, they are \{20, 24, 28, 32, 36\} / \{12, 16, 20, 24, 28, 32\}, with 28 / 28 selected.
For clearing, they are \{24, 28, 32, 36\} / \{16, 20, 24, 28\}, with 28 / 24 selected.

\paragraph{Measures.}
In the runs of Table~\ref{tab:b40-compaction}, every method completes all 246 scored sessions of the base library, and Table~\ref{tab:motiv-compaction} gives cohort completion on long sessions.
The measures of Table~\ref{tab:b40-compaction} cover the same window as request throughput.
\emph{Session time} is the mean time from admission to the last request, derived by Little's law~\citep{little1961} as live sessions $\times$ requests per session $\div$ request throughput, with the requests per session fixed by the library (Appendix~\ref{app:setup}).
\emph{Cache per session} is the cache memory that the engine holds, averaged over time, per live session, excluding cached prefixes that the engine may evict.
\emph{Cold} gives, as lost / self, the shares of returning requests whose cache was lost to memory pressure (lost) or broken by the method's own rewrite of the prompt inside the cached prefix (self).

\paragraph{Results.}
On long sessions, \sys{} admits about twice as many sessions as no compaction, 33 at a time against 16 (Table~\ref{tab:eval-serving}), each holding 0.28 against 0.34\,GiB of cache (Table~\ref{tab:b40-compaction}).
With more sessions sharing the GPU, each stays live longer, 194 against 144\,s.
Rolling masking serves less than no compaction because it rewrites the prompt inside the cached prefix at every request from the eleventh on.
Clearing rewrites inside the cached prefix far less often, and \sys{} never does (its self column is 0.0), because its switch applies a plan only when the plan invalidates no reusable cached token (\S\ref{sec:design-ebc}).

\paragraph{Response to the static cap.}
On long sessions, prefix-preserving compaction under a static cap stays flat at 6.4 to 6.6 requests per second at caps of 32 to 40 sessions (Figure~\ref{fig:app-capcurve}).
A session whose cache is lost comes back with its compacted prompt, so the loss costs less to rebuild and leaves the session smaller.
\sys{}'s admission limit reaches this throughput without a cap, at 32.7 sessions on average.

The throughput of no compaction, clearing, summarization and SinkWin falls once the live sessions' caches no longer fit in the pool.
The fall starts above 20 sessions for no compaction, above 24 for clearing and summarization, and above 32 for SinkWin.
At a cap of 28, summarization loses 10.7 caches per 100 requests against 1.5 at 24, prefills 2.29K tokens per request against 1.32K, and is all-cold in one of its two runs.
Rolling masking stays between 2.1 and 2.5 requests per second at every cap.

\paragraph{Held-out seeds.}
The methods rank the same on the held-out seeds as on the setting-selection seeds (Figure~\ref{fig:app-compaction}).
On the held-out seeds, no compaction, rolling masking, clearing and \sys{} complete 58, 13, 86 and 99\% of the scored cohort on long sessions, and 100, 62, 100 and 100\% on the base library.

\paragraph{A larger pool and offloading.}
On the held-out seeds, \sys{} at 10.9\,GiB serves about as much as the same model without compaction at 48.3\,GiB, 4.4 times the memory: 1.02$\times$ on long sessions and 0.99$\times$ on the base library.
No compaction, rolling masking and clearing serve 0.67, 0.38 and 0.84$\times$ as much as the 48.3\,GiB server on long sessions, and 0.83, 0.51 and 0.91$\times$ on the base library.
The larger server runs at a cap of 48 on long sessions and 96 on the base library, loses no cache and keeps the GPU busy throughout.
For the 9B model on SWE-bench, offloading can add no more to a server without compaction than enough GPU memory to lose no cache, as at 48.3\,GiB.
The same bound applies to keeping a lower-precision copy of an evicted cache~\citep{kvresidency}.

\section{Task-Quality Study}
\label{app:metrics-quality}

This appendix details the task-quality study of \S\ref{sec:eval-quality}.

\paragraph{Protocol.}
A fork is a request of a base-library trajectory at which earlier 9B replays compacted the session.
The 27B model continues every fork once under each rule, at the model card's sampling settings (temperature 0.7) and with the same per-request seeds for every rule.
The price and the reference rule compact at the fork and at each later request with probability 0.09 (Appendix~\ref{app:price}).
The other rules keep their settings from the 9B replays (Appendix~\ref{app:setup}).
In our port of summarization, the summary calls carry the agent's task message in place of the released method's own context, and the 27B model answers the first summary call by continuing the task.

\begin{table*}[t]
\centering
\small
\caption{Task quality on Qwen3.5-27B over 106 forks of 49 SWE-bench Verified tasks: each rule against no compaction on the same forks, with 95\% intervals.}
\label{tab:qpc27-main}
\setlength{\tabcolsep}{6pt}
\begin{tabular}{@{}lllll@{}}
\toprule
Rule & Resolved (\%) & Steps & Cumulative context & Generated tokens \\
 & (change, points) & (ratio) & (ratio) & (ratio) \\
\midrule
No compaction & 72.6 & 1 & 1 & 1 \\
Rolling masking & 61.3 ($-$11.3 [$-$20.5, $-$1.9]) & 1.50 [1.19, 1.90] & 0.92 [0.75, 1.14] & 1.29 [0.84, 2.00] \\
Tool-result clearing & \textbf{71.7} ($-$0.9 [$-$9.0, +6.1]) & 1.05 [0.85, 1.28] & 0.82 [0.71, 0.93] & 0.95 [0.64, 1.40] \\
Summarization (as ported) & 69.8 ($-$2.8 [$-$10.5, +3.7]) & 0.98 [0.76, 1.20] & \textbf{0.60} [0.52, 0.69] & 1.10 [0.86, 1.38] \\
SinkWin & 67.9 ($-$4.7 [$-$12.1, +2.0]) & 1.84 [1.45, 2.31] & 1.00 [0.84, 1.20] & 1.65 [1.09, 2.47] \\
\textbf{\sys{} (the price)} & \textbf{71.7} ($-$0.9 [$-$9.3, +6.6]) & 0.93 [0.74, 1.22] & 0.64 [0.54, 0.77] & 0.73 [0.50, 1.08] \\
\bottomrule
\end{tabular}
\end{table*}

\paragraph{Outcome and context measures.}
\emph{Resolved} is the share of forks whose submitted patch passes SWE-bench's tests, with its change in percentage points.
A continuation counts as unresolved if, before it submits, it reaches 500 steps after the fork, the model's context length counted on the history before masking, or the memory limit of its sandbox.
\emph{Steps} are the agent's requests after the fork, summed over the forks, as a ratio to no compaction.
\emph{Cumulative context} (``Tokens held'' in Figure~\ref{fig:eval-quality}) sums over a continuation's requests the prompt tokens of each, clipped at the engine's maximum length of 65,536, plus the recurrent state.
The sum includes summarization's summary calls and counts for SinkWin only the tokens SinkWin keeps, at most 11,824 per prompt.
The cumulative context ratio of \S\ref{sec:eval-quality} is the geometric mean of the per-fork ratios to no compaction.
\emph{Generated tokens} are the tokens the model generates after the fork, in the agent's requests and summarization's summary calls, summed over the forks, as a ratio to no compaction.

\begin{table}[htb]
\centering
\small
\caption{Repeated calls and missing-file errors per 100 tool calls on Qwen3.5-27B: change of each rule from no compaction on the same forks, with 95\% intervals.}
\label{tab:qpc27-more}
\setlength{\tabcolsep}{4pt}
\fitwidth{\begin{tabular}{@{}lll@{}}
\toprule
Rule & Repeated calls & Missing-file errors \\
 & (per 100 calls) & (per 100 calls) \\
\midrule
Rolling masking & +5.8 [+2.6, +9.5] & +0.41 [$-$0.02, +0.84] \\
Tool-result clearing & +1.7 [+0.3, +3.5] & +0.16 [$-$0.07, +0.40] \\
Summarization (as ported) & $-$1.0 [$-$1.9, $-$0.1] & +0.86 [+0.52, +1.23] \\
SinkWin & +2.0 [+0.2, +4.3] & +0.24 [$-$0.05, +0.53] \\
Reference rule & +0.9 [$-$0.2, +2.0] & +0.21 [$-$0.12, +0.55] \\
\textbf{\sys{} (the price)} & +4.7 [+2.9, +6.6] & +0.35 [$-$0.02, +0.73] \\
\bottomrule
\end{tabular}}
\end{table}

\paragraph{Tool-call measures.}
\emph{Repeated calls} are tool calls identical, up to white space, to an earlier tool call of the same continuation, before or after the fork.
\emph{Missing-file errors} are tool results that report a missing file or directory that their call names.
Both count per 100 tool calls after the fork and leave out loop steps, responses whose first tool call and its result equal those of one of the two responses before.

\paragraph{Compactions.}
The compactions per continuation of \S\ref{sec:eval-quality} count, for the price and the reference rule, the fork and each sampled later request at which the rule masked at least one result, as the mean over the 106 continuations.

\paragraph{Summary calls.}
\emph{Model time in summary calls} is the share of summarization's model time spent in its summary calls, both summed over the forks.
A request's model time runs from sending it to receiving its response, and the agent waits for every summary call.
The other rules make no model calls besides the agent's requests.

\paragraph{Intervals and marks.}
Intervals are 95\% bootstrap intervals over tasks from 10,000 resamples, with a task's forks resampled together.
In Figure~\ref{fig:eval-quality}, a gray tile marks an interval that excludes no change, with a check mark where the rule is better than no compaction and a cross where it is worse.
Bold marks the best compaction rule of a column at the printed precision, ties included, except in the column of model time in summary calls.

\paragraph{Forks that loop.}
On five forks, the continuation without compaction loops until the 500-step limit.
The price ended all five with a patch, one of them correct, and these forks weigh on every ratio because steps are summed over the forks.
Without these five forks, the price, like every other rule, takes more steps than no compaction, 1.20$\times$ [1.00, 1.48], while its cumulative context ratio is 0.70 [0.60, 0.84].
Over all 106 forks, the price takes more steps than no compaction on 55 forks and fewer on 47, with a median per-fork ratio of 1.03.

\section{Re-fetch-Aware Pricing}
\label{app:price}

This appendix details the re-fetch predictor and pricing rule of \S\ref{sec:design-price}, evaluated in \S\ref{sec:eval-quality}.

\begin{figure}[t]
\centering
\includegraphics[width=\linewidth]{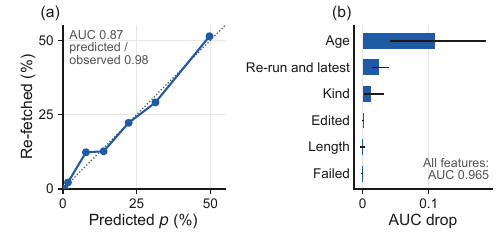}
\caption{The re-fetch probability $p$ on Qwen3.5-27B.
(a) Share of masked results re-fetched, by decile of $p$, with each fork left out of both fitting stages.
(b) Drop in cross-validated AUC when a group of features is left out; error bars show 95\% bootstrap intervals.}
\label{fig:app-p}
\end{figure}

\paragraph{The fit.}
The features of $p$ (Eq.~\eqref{eq:p}) are standardized, and length and age each enter as a logarithm and its square.
The kind of tool call enters as one indicator per kind: a file view, search, listing, test or script run, git command, diff, edit or other.
A re-fetch of a tool result is a tool call that repeats that result's call, returns the same tool result, views at least half of the same lines, or runs the same search or test.
The first fitting stage (\S\ref{sec:design-price}) does not count a call that repeats one of the two calls before it.
The second stage counts each re-fetching call once, for the most recent masked copy it brings back.
The sampled requests, which stand in for cache losses, are a session's fork and each later request with probability 0.09, the rate per request at which a session already compacted once was compacted again in earlier Qwen3.5-9B replays.

For Qwen3.5-27B, the first stage uses 145 sessions without compaction, in which 4,613 of 536,685 pairs of a result and a sampled request are followed by a re-fetch.
The first stage's ranking separates the re-fetched pairs from the others with a cross-validated AUC of 0.965, with its regularization penalty chosen by five-fold cross-validation over forks.

The second stage uses 30 sessions in which every older tool result longer than the placeholder is masked at the fork and at the sampled later requests.
Of the 3,638 masked results in these sessions, 473 (13\%) were fetched again.
On these masked results, the first stage's ranking $w^{\top}x$ still separates the re-fetched ones (AUC 0.86), and the fit gives $\beta_0 = 0.40$, $\beta_1 = 0.73$ and $\beta_2 = 1.02$.

For the price (Eq.~\eqref{eq:price}), $\bar L$ is 52 requests, the mean number that the model's sessions without compaction still send after a loss.
$\bar L$ takes the smaller of this mean computed with and without the sessions that reach the step limit.
The mean re-fetch delay $d$ per kind of tool call, measured on the second stage's masked sessions, ranges from 8 to 29 requests.
Kinds without a re-fetch in those sessions use the pooled value of 16.
In total, the fit has about 30 values.

\paragraph{What predicts a re-fetch.}
Age carries most of the ranking: leaving it out lowers the first stage's cross-validated AUC from 0.965 to 0.855, and age alone reaches 0.920 (Figure~\ref{fig:app-p}b).
The re-run and latest features say whether a newer result of the call exists.
Leaving out both features lowers the AUC by 0.024, and leaving out either alone costs almost nothing.
Leaving out the kind of call lowers the AUC by 0.012, and the edited, failed and length features do not change the ranking.
A result that is still the latest of its call has a $p$ of 28\% one request after it arrives, 9.5\% after 20 and 1.4\% after 100.
Once its call has run again, $p$ stays below 0.7\%.
Length moves $p$ little: $p$ lies between 3.4\% and 5.5\% for a latest result of 13 to 5,000 tokens.

\paragraph{Calibration on held-out forks.}
We refit $p$ once per fork of the second stage, each time leaving that fork out of both stages.
Refitted this way, $p$ ranks the re-fetched masked results with an AUC of 0.87, predicts 0.98 of the observed re-fetch count (Figure~\ref{fig:app-p}a), and has a Brier score of 0.088, against 0.113 for a constant rate.
With tasks resampled, the 95\% intervals are 0.81 to 0.91 for the AUC and 0.83 to 1.28 for the ratio of predicted to observed count.
Leaving out one whole task or repository at a time, instead of a fork, gives the same AUC and Brier score, predicts 0.99 and 1.00 of the observed count, and leaves largest decile gaps of 4.6 and 2.6 points between predicted and observed rates.
On the 70 forks outside the fit, the agent re-fetched 0.92 of the predicted count under the price (95\% interval 0.75 to 1.10).

\begin{figure}[t]
\centering
\includegraphics[width=\linewidth]{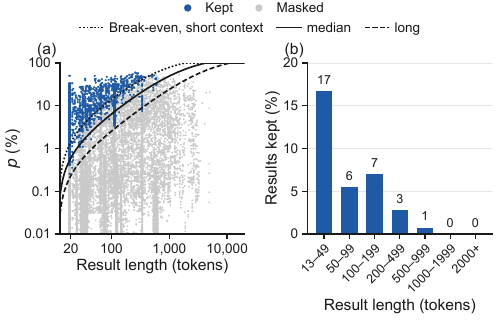}
\caption{The price's decision for each older tool result at the sampled requests of the Qwen3.5-27B sessions without compaction, with each result judged on its own.
(a) $p$ against length; a result is kept when $p$ lies above the break-even line of its request's context.
The three lines show the break-even at the 10th, 50th and 90th percentile of the context over the results, with the pooled delay $d$.
(b) Share of results kept, by length.}
\label{fig:app-price}
\end{figure}

\paragraph{What the price masks.}
The price keeps mostly short results.
Eq.~\eqref{eq:price} keeps a result when $p$ exceeds $(s-b)\bar L / (c + s\max(0,\bar L-d))$, a break-even that rises with the result's length (Figure~\ref{fig:app-price}a).
No result of 1,000 tokens or more has $p$ above its own break-even.
At a given request, the price therefore keeps 16.7, 5.5, 7.0, 2.8 and 0.8\% of the older results of 13--49, 50--99, 100--199, 200--499 and 500--999 tokens (Figure~\ref{fig:app-price}b).
By kind of call, the price keeps 21\% of git diffs, 12\% of test or script runs, 8.9\% of file views, 6.5\% of searches and 0.02\% of edits.

Applied offline to the 145 sessions, the price removes 194 tokens per request, about 98\% of the 198 removed when every older result is masked.
Judged one pair at a time, the price keeps 9.9\% of the first stage's 536,685 result--request pairs and 3.0\% of their tokens.

\paragraph{The price against masking every older result.}
On the 30 forks of the second fitting stage, whose sessions the fit of $p$ used, masking every older result resolves 20, takes 119 steps per fork (1.34$\times$ no compaction) and re-fetches 15.8 masked results per fork.
The price resolves 23, takes 77 steps per fork (0.87$\times$) and re-fetches 6.9 masked results per fork, while no compaction resolves 22.
On the 70 forks outside the fit, the price masks 79\% of the older results at the fork and removes 98.5\% of the tokens that masking all of them would remove.
No result that the price keeps on these forks is longer than 224 tokens.

\paragraph{Forks in the fit.}
The fit used, in part, sessions continuing 36 of the 106 forks of the task-quality study (\S\ref{sec:eval-quality}, Appendix~\ref{app:metrics-quality}).
Against the reference rule, which has no fitted part, the price resolves 2.8 points more on these 36 forks and 1.4 points less on the other 70.
On those 70 forks, the price resolves 68.6\% against 72.9\% without compaction ($-$4.3 points, 95\% interval [$-$13.0, +3.6]) and has a cumulative context ratio of 0.68.
On the same 70 forks, the reference rule resolves 70.0\%, clearing 71.4\%, summarization 68.6\%, and rolling masking and SinkWin 65.7\%.

\end{document}